\documentclass[lettersize,journal]{IEEEtran}
\usepackage{amsmath,amsfonts}
\usepackage{graphicx}
\usepackage{cite}
\usepackage{setspace}

\usepackage{eso-pic}
\newcommand{\arxivnotice}{\AddToShipoutPictureBG*{%
  \AtPageUpperLeft{\put(61,-50){\parbox[b]{490pt}{\centering\fontsize{7}{8.2}\selectfont
    This is the author's accepted version of: S.~Lim, J.-H.~Kim, S.~Moon, J.~Cha, D.~Seo, J.~Kim, H.~Lee, J.~Lee, and J.-Y.~Kim, ``Adelia: A 4-nm LLM Processing Unit With Streamlined Dataflow and Dual-Mode Parallelism for Maximizing Hardware Efficiency,'' \emph{IEEE Journal of Solid-State Circuits}, vol.~61, no.~4, pp.~1513--1525, April 2026.\\
    Published version: \mbox{\ifdefined\pdfstartlink\pdfstartlink attr{/Border[0 0 0]} user{/Subtype/Link/A<</S/URI/URI(https://doi.org/10.1109/JSSC.2026.3663603)>>}\fi https://doi.org/10.1109/JSSC.2026.3663603\ifdefined\pdfstartlink\pdfendlink\fi}}}}%
  \AtPageLowerLeft{\put(48,14){\parbox[b]{516pt}{\fontsize{7}{8.2}\selectfont
    \copyright~2026 IEEE. Personal use of this material is permitted. Permission from IEEE must be obtained for all other uses, in any current or future media, including reprinting/republishing this material for advertising or promotional purposes, creating new collective works, for resale or redistribution to servers or lists, or reuse of any copyrighted component of this work in other works.}}}}}

\begin{document}
\arxivnotice

\title{Adelia: A 4nm LLM Processing Unit with Streamlined Dataflow and Dual-Mode Parallelism for Maximizing Hardware Efficiency}

\author{
    *Sukbin Lim,~\IEEEmembership{Member,~IEEE, }*Jung-Hoon Kim,~\IEEEmembership{Graduate Student Member,~IEEE, }\\Seungjae Moon,~\IEEEmembership{Member,~IEEE, }Junseo Cha,~\IEEEmembership{Member,~IEEE, }Dongjin Seo,~\IEEEmembership{Member,~IEEE, }\\Jongho Kim,~\IEEEmembership{Member,~IEEE, }Hunjong Lee,~\IEEEmembership{Member,~IEEE, }Jinwon Lee,~\IEEEmembership{Member,~IEEE, }\\and Joo-Young Kim,~\IEEEmembership{Senior Member,~IEEE} (*: equal contribution)
}

\maketitle

\begin{abstract}
The proliferation of large language models as cross-domain foundation models is fueled by aggressive scaling in both parameter counts and inference-time computation. The emergence of sophisticated reasoning models further accelerates this trend, demanding longer context windows and escalating the computational and memory burdens of inference. A fundamental challenge arises from the bimodal nature of large language model (LLM) inference, which consists of a compute-bound prefill phase and a memory-bound decode phase. This duality creates a significant performance bottleneck for conventional architectures like GPUs and NPUs, which are typically optimized for only one phase, leading to severe underutilization of resources in the other. This paper introduces Adelia, a novel LLM inference accelerator designed to resolve this challenge by co-optimizing for both memory and compute efficiency. Adelia features a streamlined dataflow that aligns sustained compute throughput with available external memory bandwidth, maximizing utilization across both inference phases. Its architecture features powerful matrix and vector execution engines fed by a systolic parameter path interconnect, which efficiently multicasts model parameters and key-value caches for spatial reuse, all orchestrated by a RISC control processor that provides dynamic instruction dispatch and enables dual-mode parallelism. By holistically addressing the bimodal bottleneck, Adelia demonstrates high performance and scalable efficiency during inference. Fabricated in Samsung's 4nm process, Adelia achieves a high throughput of 512.6 Tokens/s on Phi-3-mini with an end-to-end runtime of 5.993s, and 65.72 Tokens/s on LLaMA-30B with a runtime of 46.741s.
\end{abstract}


\section{Introduction}

\IEEEPARstart{T}{he} rapid evolution of large language models (LLMs)~\cite{vaswani2017attention, devlin2019bert, achiam2023gpt, bai2023qwen} has catalyzed an unprecedented expansion of generative AI applications. Far beyond their linguistic origins, contemporary LLMs deliver state-of-the-art performances in vision~\cite{dosovitskiy2020image}, video generation~\cite{ma2024latte}, and embodied-action tasks~\cite{black2024pi}, thereby establishing themselves as truly cross-domain foundation models. Two complementary scaling trends underlie this progress: parameter scaling~\cite{kaplan2020scaling} during pre-training, which shows that increasing model capacity yields predictable accuracy gains, and test-time compute scaling~\cite{snell2024scaling}, which boosts inference-time computation without modifying parameter counts, providing an additional step-change in quality. These advantages, however, come at the expense of dramatic growth in model size and arithmetic intensity, which now surpass the memory bandwidth, compute throughput, and energy budgets of conventional GPUs and NPUs. Consequently, the demand for efficient and scalable hardware to support LLM inference has never been greater, driving the search for new architectures capable of sustaining high utilization across both memory-bound and compute-bound phases of inference while maintaining energy efficiency and seamless scalability as model sizes continue to grow.

\begin{figure}[t]
    \centering
    \includegraphics[width=3.4in]{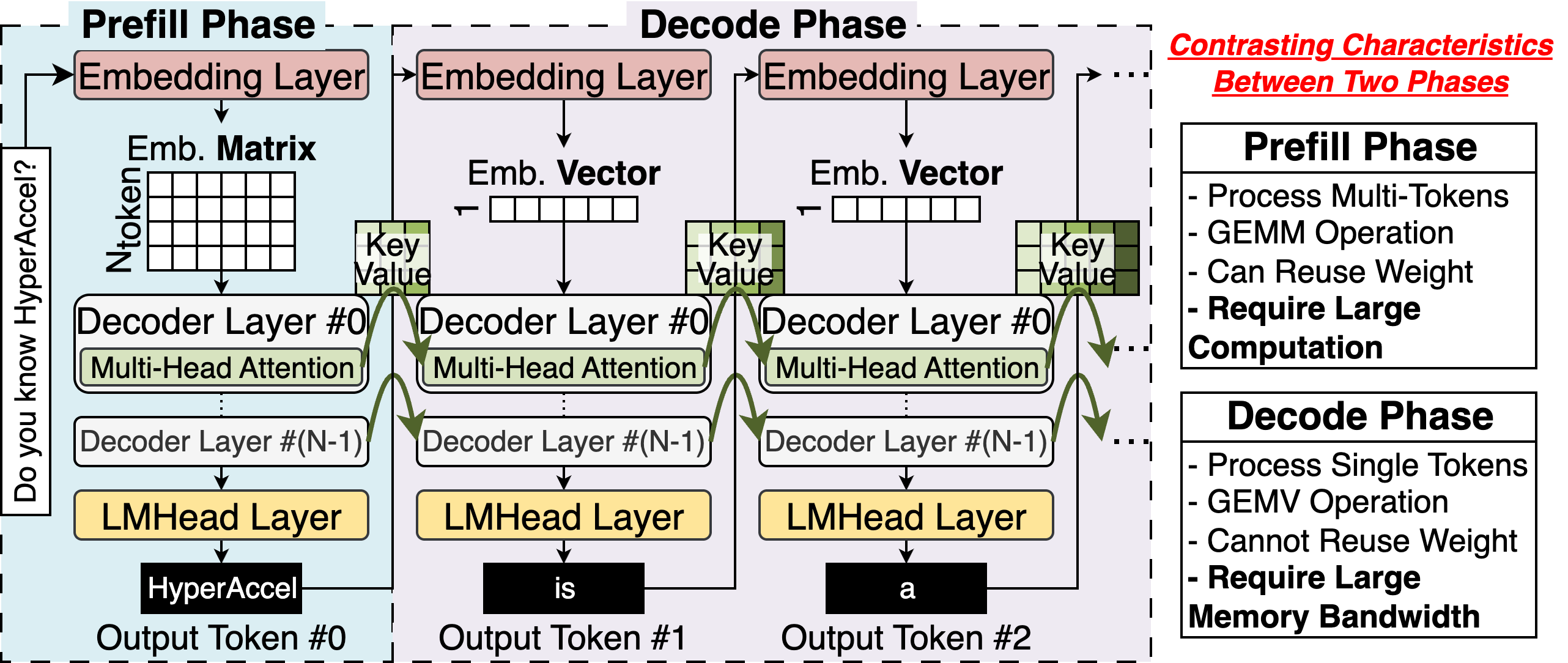}
    \caption{LLM inference with the contrasting characteristics of the prefill and decode phases.}
    \label{fig_structure}
\end{figure}

\begin{figure}[t]
    \centering
    \includegraphics[width=3.4in]{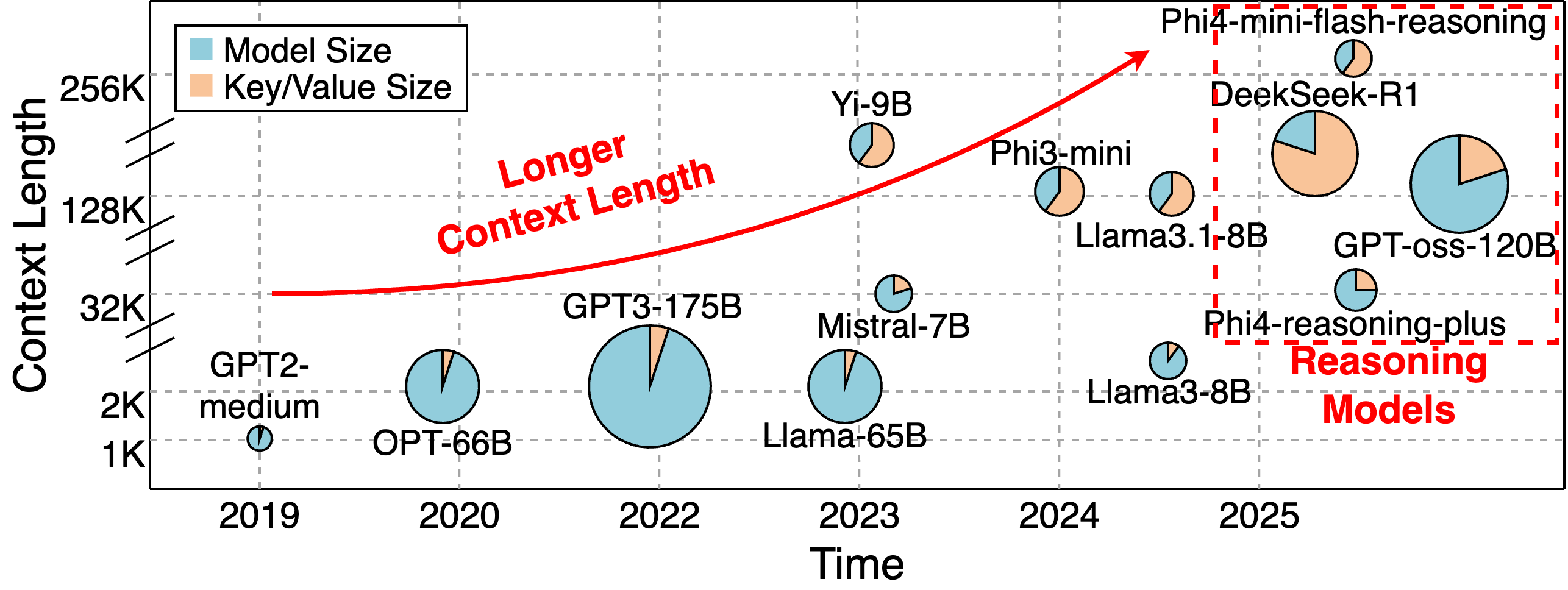}
    \caption{The increase in maximum context length over time, showing model size (blue) and K/V cache size (orange). The dashed region highlights recent reasoning-focused models.}
    \label{fig_trend}
\end{figure}

As illustrated in Fig.~\ref{fig_structure}, LLM inference comprises two fundamentally different yet tightly coupled phases. The prefill phase is compute-bound: the model executes a single forward pass over the input prompts to materialize the key–value (K/V) caches, and so performance is governed primarily by available compute capacity. In contrast, the subsequent decode phase is memory-bound: the model is auto-regressive, emitting one token at a time conditioned on the full context and reusing the K/V caches at each step. The dominant bottleneck shifts from compute throughput in prefill phase to external memory bandwidth in decode phase. This pronounced bimodality complicates the design of efficient inference systems. Recent LLM trends, further amplified by contemporary reasoning models~\cite{wei2022chain, deepseek2025deepseek, wang2022self}, have increased both prompt and generation sequence lengths through longer context windows. For instance, the circled area in Fig.~\ref{fig_trend} denotes the total memory footprint consisting of static model weights and dynamic K/V caches at maximum context length. Note that their expansion significantly escalates both compute load and memory traffic. In parallel, the growing need to serve many concurrent requests via batched inference further exacerbates resource contention. Consequently, architectures that can seamlessly allocate resources in both phases, while scaling to longer sequence lengths and larger batch sizes have become essential for large-scale LLM deployment.

\begin{figure}[t]
    \centering
    \includegraphics[width=3.4in]{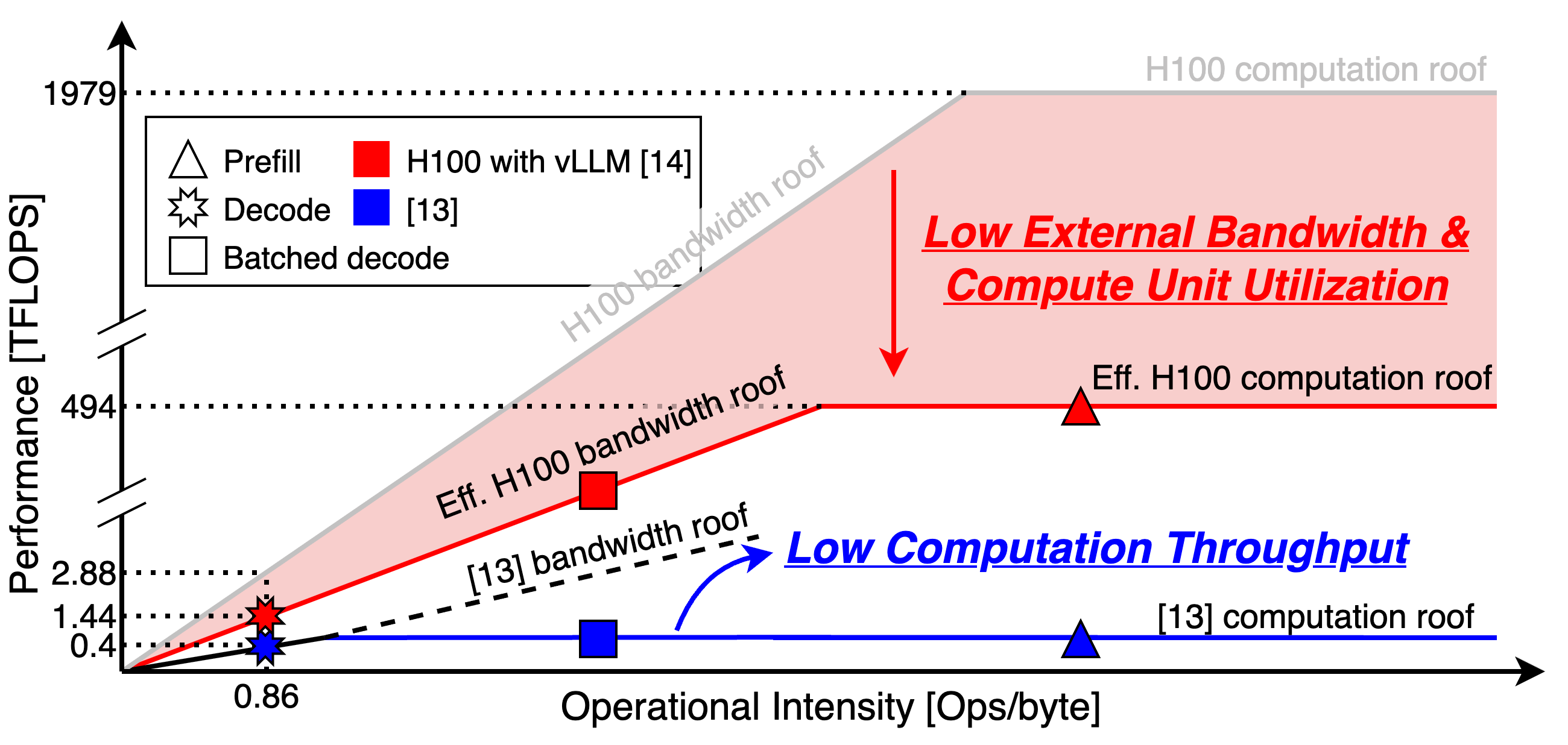}
    \caption{Roofline model of NVIDIA GPU H100 and domain-specific accelerator for various phases of LLM inference.}
    \label{fig_roofline}
\end{figure}

General-purpose GPUs have long been the de facto platform for LLM inference. However, a fundamental mismatch exists between the GPU architecture and the decode phase. For instance, GPU memory systems are characterized by a deep and intricate hierarchy, with external memory feeding multiple levels of on-chip caches. This hierarchy is tuned primarily for large, compute-intensive workloads with high data reuse, where cached data is repeatedly consumed to amortize memory traffic. Meanwhile, the decode phase of LLMs exhibits substantially lower data reuse than the prefill phase, so on-chip caching provides limited benefit, and throughput is ultimately constrained by external memory bandwidth. As a result, frequent memory stalls and low arithmetic intensity per decoding iteration incur low compute occupancy throughout the decode phase. Conversely, many recent domain-specific accelerators~\cite{hong2022dfx} that focus on the decode phase optimize memory traffic but lack compute for the prefill phase. Although high hardware utilization is achieved, the performance is significantly compromised. The inefficiencies of both approaches are depicted in Fig.~\ref{fig_roofline}. Here, the effective H100 performance represents empirical results measured via vLLM~\cite{kwon2023efficient}, a state-of-the-art open-source LLM serving framework, revealing a substantial gap compared to the theoretical hardware roofline. Consequently, it is imperative to bridge this gap between the measured effective performance and the theoretical hardware roofline. By mitigating the overheads of deep cache hierarchies, the proposed architecture aims to sustain utilization levels close to the theoretical peak across both inference phases. These factors underscore the need for specialized architectures that balance and dynamically allocate resources across both phases, sustaining high utilization and energy efficiency while scaling to longer sequence lengths and larger batch sizes.

This paper introduces Adelia, a state-of-the-art LLM inference accelerator that addresses the foregoing challenges by co-optimizing memory and compute efficiency. Adelia adopts a streamlined dataflow that aligns sustained compute throughput with available external memory bandwidth to maximize bandwidth utilization while maintaining high compute occupancy. A streamlined DMA with a systolic parameter path (SPP) interconnects the matrix execution engines (MXEs) to multicast model parameters and K/V caches fetched from external memory, enabling spatial reuse across engines and reducing redundant transfers. In addition, a RISC control processor (RCP) dispatches instructions to the execution engines and DMA. It handles dynamic tensor shapes across varying sequence lengths and selects between context and batch modes. Through continuous batching with dual-mode parallelism, Adelia delivers efficient LLM inference across diverse workloads, sequence lengths, and batch sizes.

This article is an extended version of our short conference publication on Adelia~\cite{kim2025adelia}. The rest of the article is organized as follows. Section~\ref{02} covers the background of this work. Section~\ref{03} introduces the overall architecture of Adelia. The main features are described in Sections~\ref{04},~\ref{05},~\ref{06}. Section~\ref{07} presents the implementation results. Finally, Section~\ref{08} concludes the article.

\section{Background}
\label{02}

\subsection{Accelerators for LLM Inference}

Recent LLMs with reasoning capabilities are extending context windows and generation lengths, demanding significantly higher compute throughput and memory bandwidth. This rapid growth of LLMs has placed unprecedented demands on hardware accelerators, exposing fundamental limitations of general-purpose GPUs.

During the prefill phase, GPUs process long input sequences using large-scale matrix multiplications that are theoretically compute-bound. While GPUs appear well-suited for such workloads, practical utilization often falls short of peak throughput. The primary reason is the misalignment between the GPU’s deep cache hierarchy and the dataflow characteristics of transformer layers. Multiple cache levels, such as L1 and L2 caches and crossbar, separate the streaming multiprocessors (SMs) from external memory. Consequently, the compute resources are not fully utilized during prefill execution, reducing effective throughput despite prefill being compute-bound.

\begin{figure}[t]
    \centering
    \includegraphics[width=3.4in]{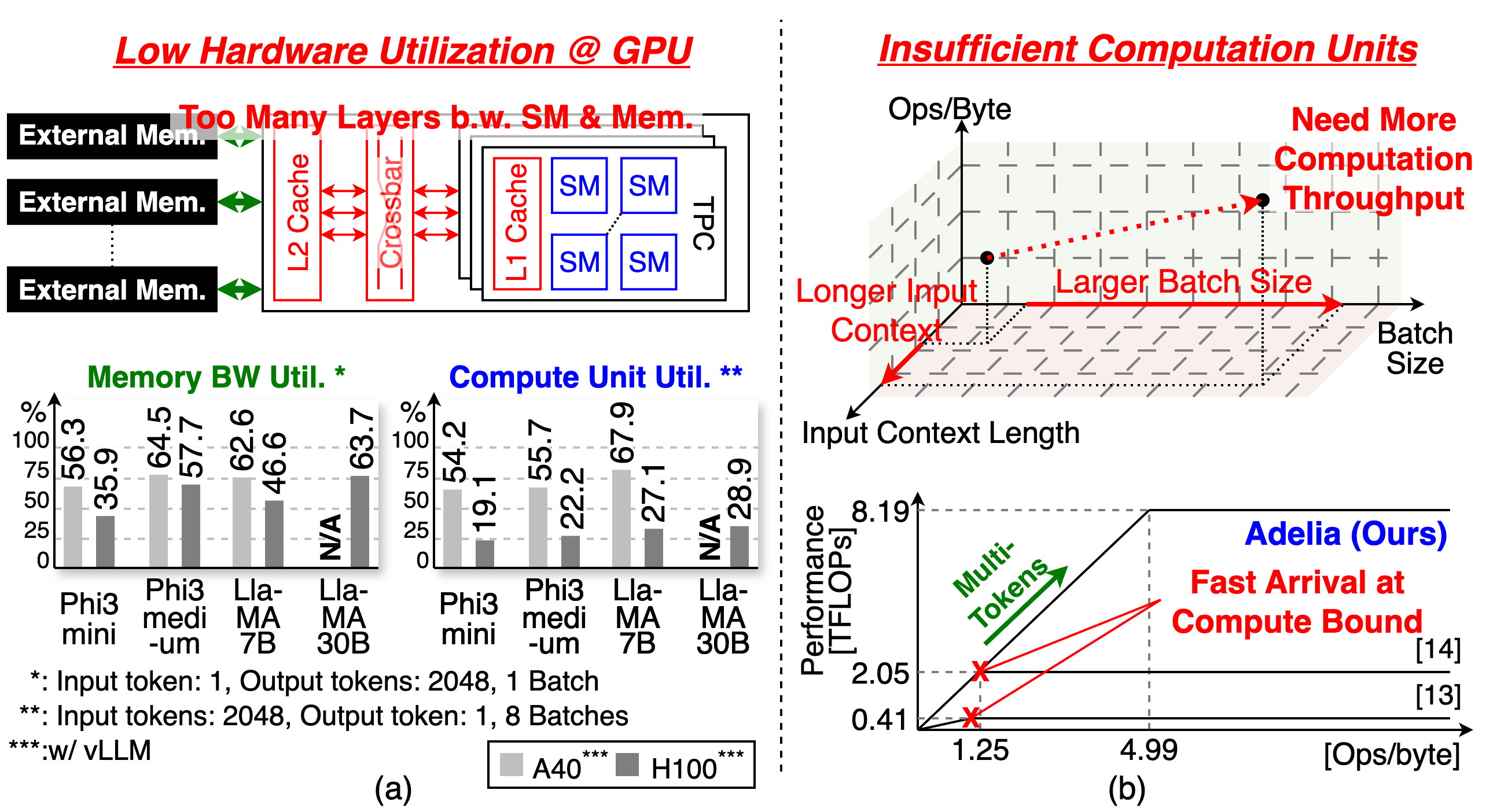}
    \caption{(a) GPU architecture and its utilization for various models. (b) Insufficient computation units of domain specific accelerators.}
    \label{fig_LLM_accelerator}
\end{figure}

In the decode phase, the inefficiency becomes even more pronounced. Auto-regressive generation requires sequential token emission, where each step must attend to all previously generated tokens. This process requires repeated access to the entire K/V caches and model parameters. Moreover, K/V caches grow with sequence length and exhibits little temporal locality. The complex memory hierarchy of GPUs suffers from frequent stalls when its compute units need to wait for data. Since throughput is fundamentally constrained by external memory bandwidth, GPUs suffer from low hardware utilization during LLM inference, ultimately limiting their scalability for large-scale LLM deployment. As shown in Fig.~\ref{fig_LLM_accelerator}(a), these effects manifest as low effective hardware utilization across tested models, with worst-case utilizations dropping to 35.9\% for memory bandwidth in the decode phase and 19.1\% for compute units even in the compute-intensive prefill phase.

To mitigate these GPU limitations, software-level optimizations such as FlashAttention~\cite{dao2022flashattention} and PagedAttention in vLLM have been introduced to optimize memory access patterns and K/V cache management. However, empirical measurements using frameworks like vLLM reveal that substantial gaps remain due to architectural overheads, representing the practical limits of standard software-hardware stacks. Beyond software solutions, domain-specific accelerators \cite{stevens2021softermax, hong2022dfx, moon2024lpu, zhao2024alisa, wang2025lad, kim2025oaken, lee2024cost} have emerged with a focus on mitigating memory bottlenecks in the decode phase. They introduce techniques such as efficient softmax handling, locality-aware decoding, quantization of K/V caches, and processing-in-memory to reduce external memory traffic and improve bandwidth efficiency. These approaches successfully alleviate some of the decode phase bottlenecks, enabling higher token throughput compared to GPUs. However, these accelerators that are optimized almost exclusively for memory-bound workloads typically possess insufficient compute resources. As a result, they fail to deliver high performance for actual LLM serving. Fig.~\ref{fig_LLM_accelerator}(b) illustrates that increasing input token lengths and batch sizes demand more computational power beyond what these memory-centric designs can provide. These weaknesses highlight the need for a new architecture that can simultaneously address compute deficiency in prefill and bandwidth inefficiency in decode.

Disaggregated serving systems attempt to optimize resources by separating prefill and decode phases onto different hardware pools, typically pairing high-performance GPUs for prefill with lower-cost GPUs for decode \cite{patel2024splitwise}. However, this approach still faces the fundamental limitation of innate architectural mismatch between complex cache hierarchies and bandwidth utilization during the decode phase, yielding only marginal efficiency gains. Moreover, disaggregation necessitates the migration of large Key-Value (KV) caches between nodes, introducing significant network communication overhead after the prefill phase that negates the benefits of such systems. Furthermore, maintaining high utilization across physically separated pools is challenging due to the dynamic variation in request configuration and cache sizes, which frequently leads to load imbalance \cite{moon2025hybe}. Therefore, a chip that unifies these phases on a single chip would ensure that the decode phase is executed on a hardware explicitly optimized for memory bandwidth utilization and eliminate KV migration overhead entirely.

\subsection{Batched LLM Inference}

\begin{figure}[t]
    \centering
    \includegraphics[width=3.4in]{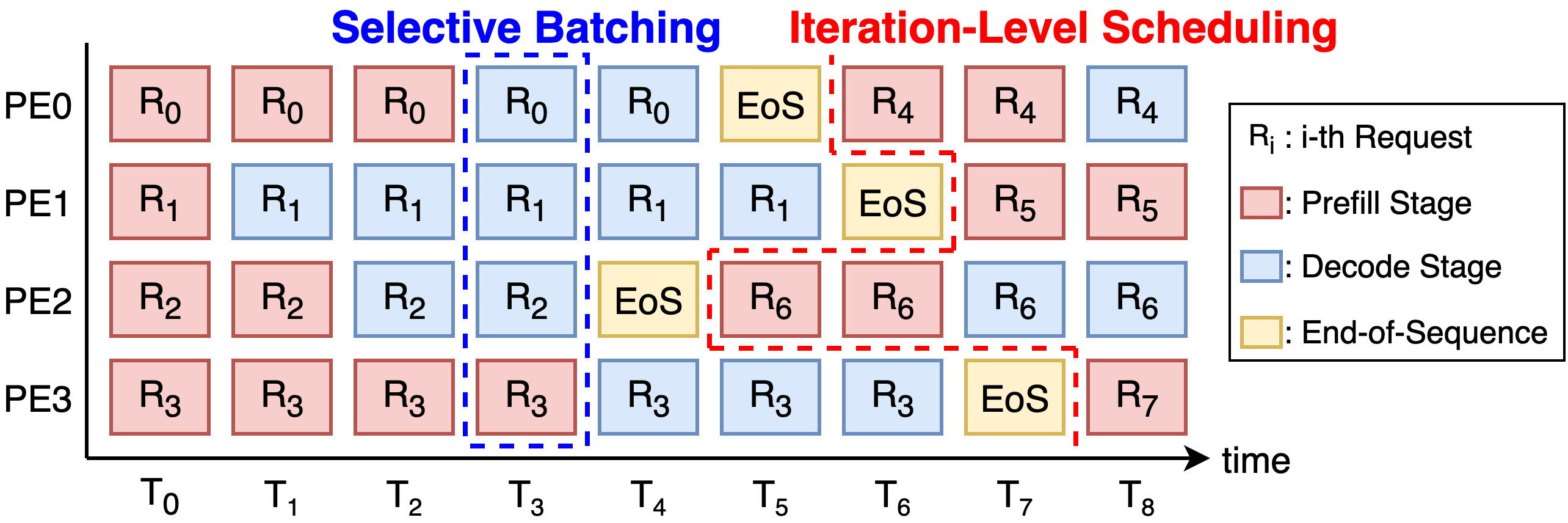}
    \caption{Selective batching and iteration-level scheduling in continuous batching.}
    \label{fig_contibatch}
\end{figure}

To be practical beyond raw hardware capability, practical LLM serving systems must handle concurrent user requests efficiently. The standard approach is batched LLM inference, in which multiple requests are grouped and processed together to improve throughput. This approach enables parameters fetched from external memory to be reused across multiple requests, thereby reducing the relative overhead of memory accesses and redundant memory traffic. By aggregating requests, batching increases the arithmetic intensity per operation and allows accelerators to exploit parallelism more effectively, thereby enhancing throughput.

However, batching introduces inherent inefficiencies. In the prefill phase, all requests in a batch are padded to the length of the longest input prompt, leading to wasted computation on shorter sequences. Similarly, in the decode phase, generation continues until the last request in the batch produces its end-of-sequence (EoS) token. Requests that terminate earlier cannot be retired immediately, resulting in underutilization of hardware resources. These inefficiencies are particularly pronounced when requests exhibit diverse input lengths and output distributions, as is common in interactive LLM services.

To alleviate these issues, advanced batching techniques have been developed. A prominent approach is continuous batching~\cite{agrawal2024taming, he2024deferred, pang2025optimizing}, where requests are dynamically inserted into and removed from a running batch without requiring global synchronization. This technique avoids idle padding by allowing new requests to occupy compute slots freed by completed ones, thereby sustaining high hardware utilization as depicted in Fig.~\ref{fig_contibatch}. Within this technique, selective batching separates non-attention operations from attention kernels, allowing token-level parallelization of non-attention operations while handling context-dependent attention operations independently. Iteration-level scheduling interleaves concurrent requests at each decoding step, mitigating stragglers and improving latency fairness without sacrificing throughput. Together, these techniques enhance the efficiency of continuous batching by balancing fine-grained parallelism with adaptive scheduling for heterogeneous request streams. Recent serving frameworks, including Orca \cite{yu2022orca}, incorporate these techniques to balance throughput and latency across thousands of concurrent requests.

However, implementing continuous batching solely via software orchestration introduces significant latency overheads. In conventional architectures, the host CPU must continuously monitor the EoS status of every request to manage the eviction of completed sequences and the injection of new ones. This dependency necessitates frequent host-device synchronization and kernel launches, inevitably creating pipeline bubbles. Furthermore, the irregular tensor shapes, which vary dynamically across requests in a batch, pose a fundamental challenge for accelerators that rely on statically compiled descriptors, often leading to low utilization.

Overall, batched LLM inference represents a crucial software–hardware co-design challenge. While batching enhances throughput, it must be carefully orchestrated to avoid degradation in responsiveness and efficiency. Thus, modern accelerators increasingly integrate hardware-native support for continuous batching and adaptive scheduling to deliver both high throughput and low latency in real-world serving scenarios.

\section{Overall Architecture of Adelia}
\label{03}

\begin{figure}[t]
    \centering
    \includegraphics[width=3.4in]{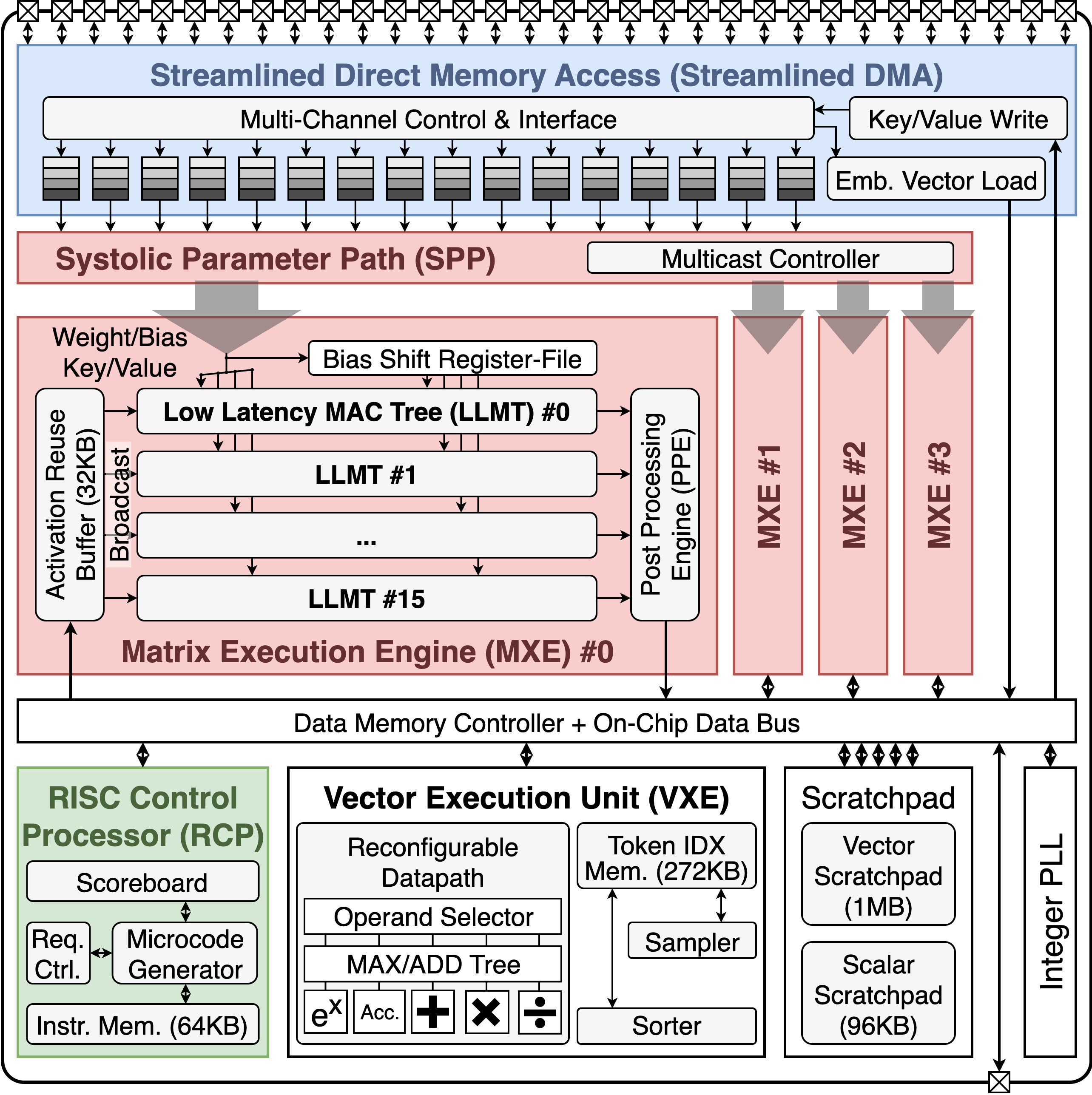}
    \caption{Overall architecture of Adelia.}
    \label{fig_overall}
\end{figure}

The overall architecture of Adelia is illustrated in Fig.~\ref{fig_overall}. Adelia is a specialized processor for LLM inference that delivers high computational throughput while sustaining efficient use of external memory bandwidth, meeting the demands of state-of-the-art LLMs characterized by massively parallel data processing.

At the heart of Adelia is the integration of the streamlined DMA with the SPP. The streamlined DMA sustains high external memory bandwidth utilization between external memory and the compute engines, ensuring that data supply keeps pace with large-scale matrix operations. The SPP provides a dedicated multicast path from external memory to the MXEs, enabling spatial reuse of model parameters and K/V caches across compute engines, which reduces redundant transfers and relieves bandwidth pressure.

Each MXE implements 16 multiply–accumulate (MAC) trees configured for FP16 general matrix–matrix multiplication (GEMM), which is the dominant computation in LLM inference requiring massive parallel data processing. Notably, the MXEs implement native FP16 arithmetic to prioritize model fidelity given the auto-regressive nature of LLM inference. To support non-GEMM computations, Adelia incorporates a vector execution engine (VXE) operating at FP32. The VXE provides a reconfigurable datapath for vector and element-wise operations that benefit from higher precision, including token embedding, normalization, softmax, and related reductions. Common sequences can be fused to improve locality and reduce intermediate memory traffic, which increases sustained throughput for complex functions. Due to the auto-regressive nature of LLM inference, small rounding errors can accumulate across decoding steps and degrade quality. Adelia therefore assigns precision-sensitive stages to the FP32 VXE, limiting error propagation and preserving output quality across models and tasks.

Lastly, the RCP manages the entire execution at runtime. It dispatches instructions to the MXEs, VXE, and the streamlined DMA, configures SPP multicast groups, and prefetches operands to keep the execution engines constantly fed. It also handles dynamic tensor shapes across varying sequence lengths. A key role of the RCP is to dynamically switch between two operational modes to address the bimodal nature of LLM inference. The first is a context mode, optimized for the compute-intensive prefill phase of a single request. The second is a batch mode, designed for the memory-bound decode phase by concurrently processing single tokens from multiple requests. The mode is intelligently selected during runtime based on the request queue status and performance targets such as time-to-first-token (TTFT) and time-between-tokens (TBT). Through this dual-mode parallelism, orchestrated via continuous batching, Adelia sustains high utilization and strong performance across workloads with diverse input prompt lengths and unpredictable generation lengths due to random EoS tokens.

\section{Streamlined Dataflow}
\label{04}

\subsection{Streamlined DMA}

\begin{figure}[t]
    \centering
    \includegraphics[width=3.4in]{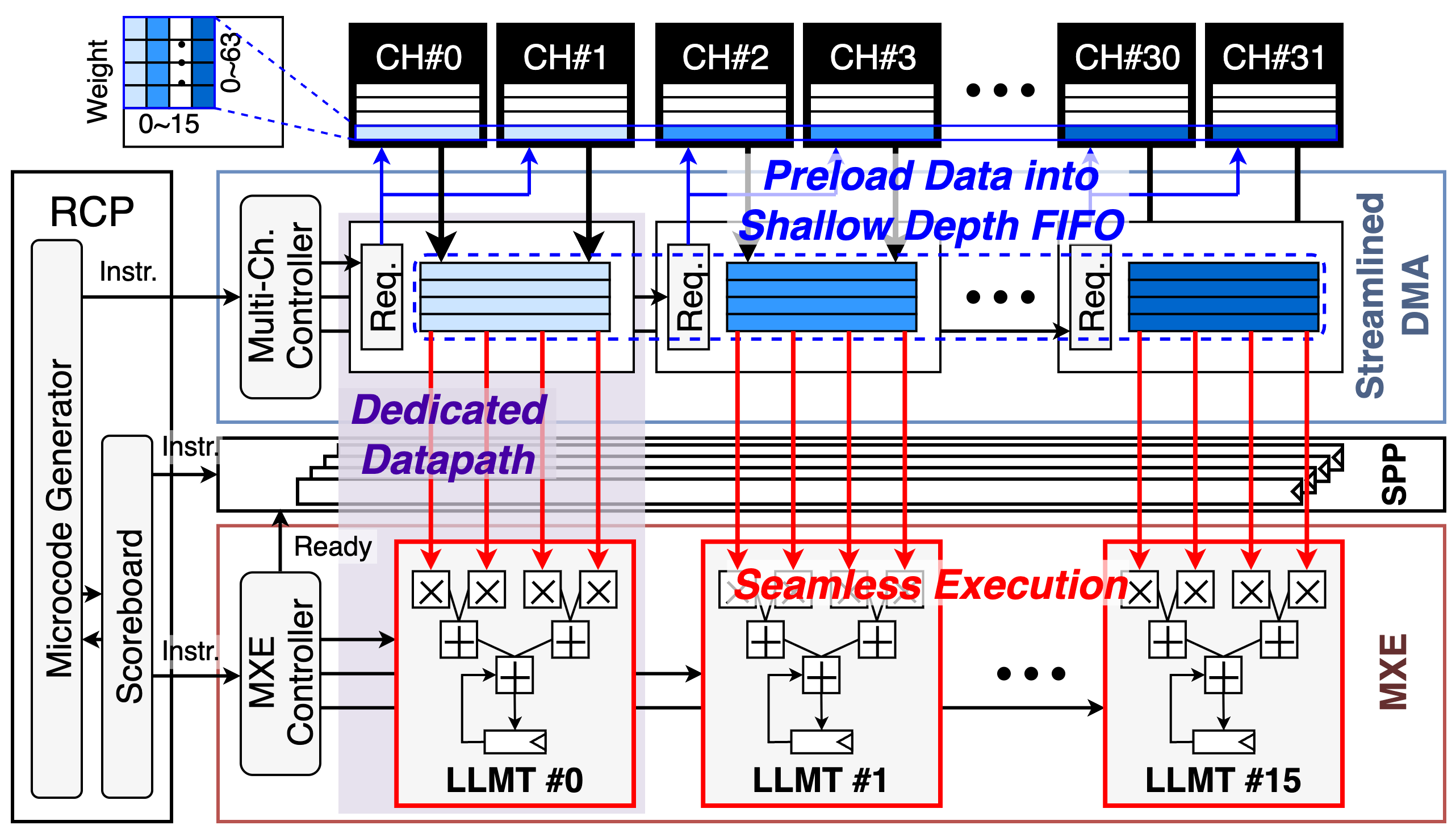}
    \caption{Streamlined dataflow architecture.}
    \label{fig_dataflow}
\end{figure}

The streamlined DMA, illustrated in Fig.\ref{fig_dataflow}, provides dedicated datapaths from all external memory channels to the execution engines to maximize bandwidth utilization. It sustains long, contiguous read bursts for model parameters and the ever-growing K/V caches, thereby maintaining near-maximum burst length with minimal stalls. The streamed data feeds the execution engines with weights and biases for GEMM and with gamma, beta, and embedding tables for non-GEMM operations, keeping the execution engines well utilized. Unlike conventional DMA controllers that can introduce overhead and stalls, Adelia's streamlined design is tightly coupled with the compute engines, ensuring a continuous and predictable data supply that is critical for bandwidth-sensitive LLM inference. To this end, RCP orchestrates all engines, including streamlined DMA, SPP, and MXEs, by issuing instructions and thereby enabling an instruction pipelining scheme that ensures continuous operation with maximum bandwidth utilization.

\subsection{Hardware-Aware Memory Mapping}

\begin{figure}[t]
    \centering
    \includegraphics[width=3.4in]{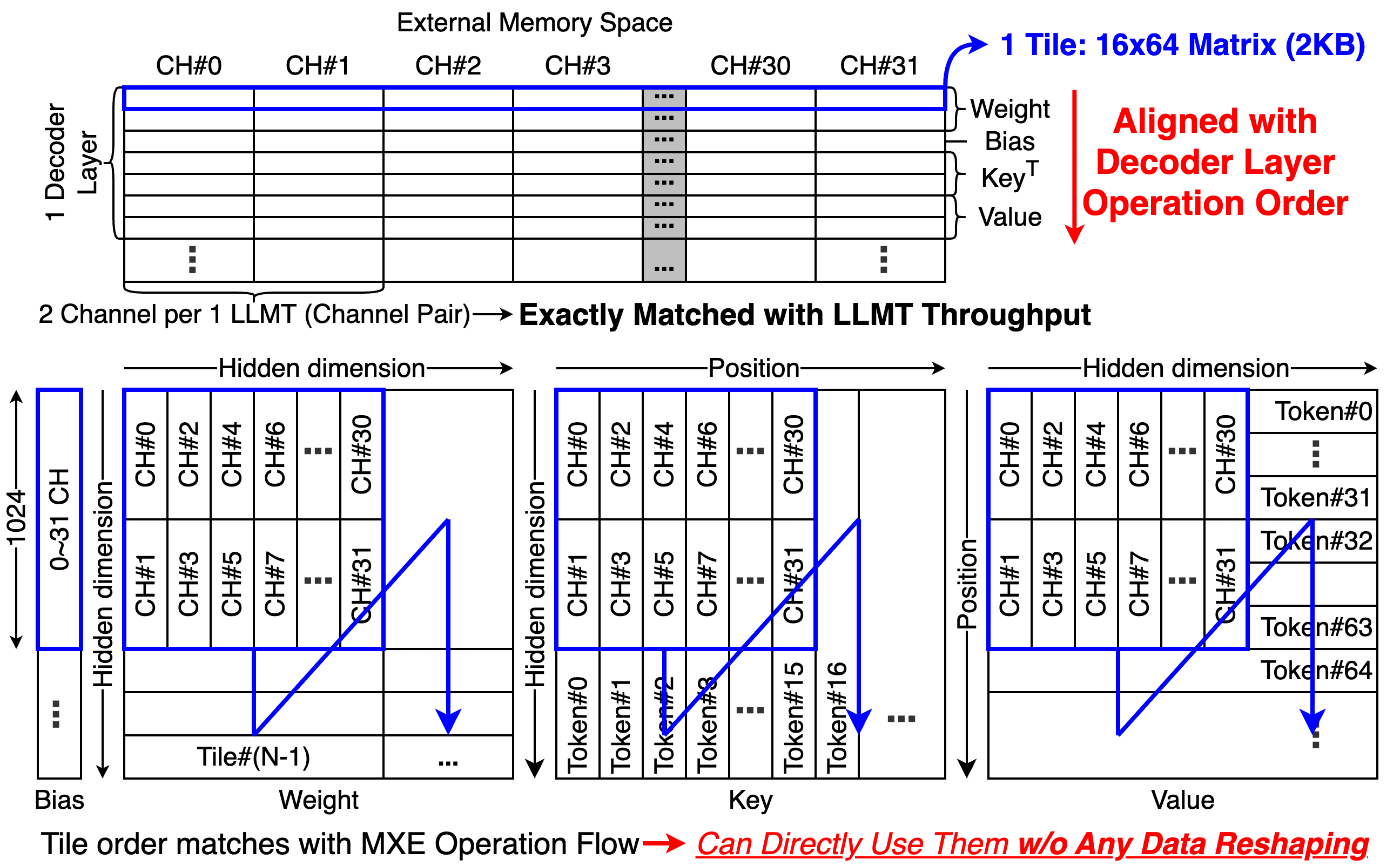}
    \caption{Hardware-aware memory mapping that aligns with dataflow of Adelia to alleviate memory bottlenecks.}
    \label{fig_mem_mapping}
\end{figure}

\begin{figure}[t]
    \centering
    \includegraphics[width=3.4in]{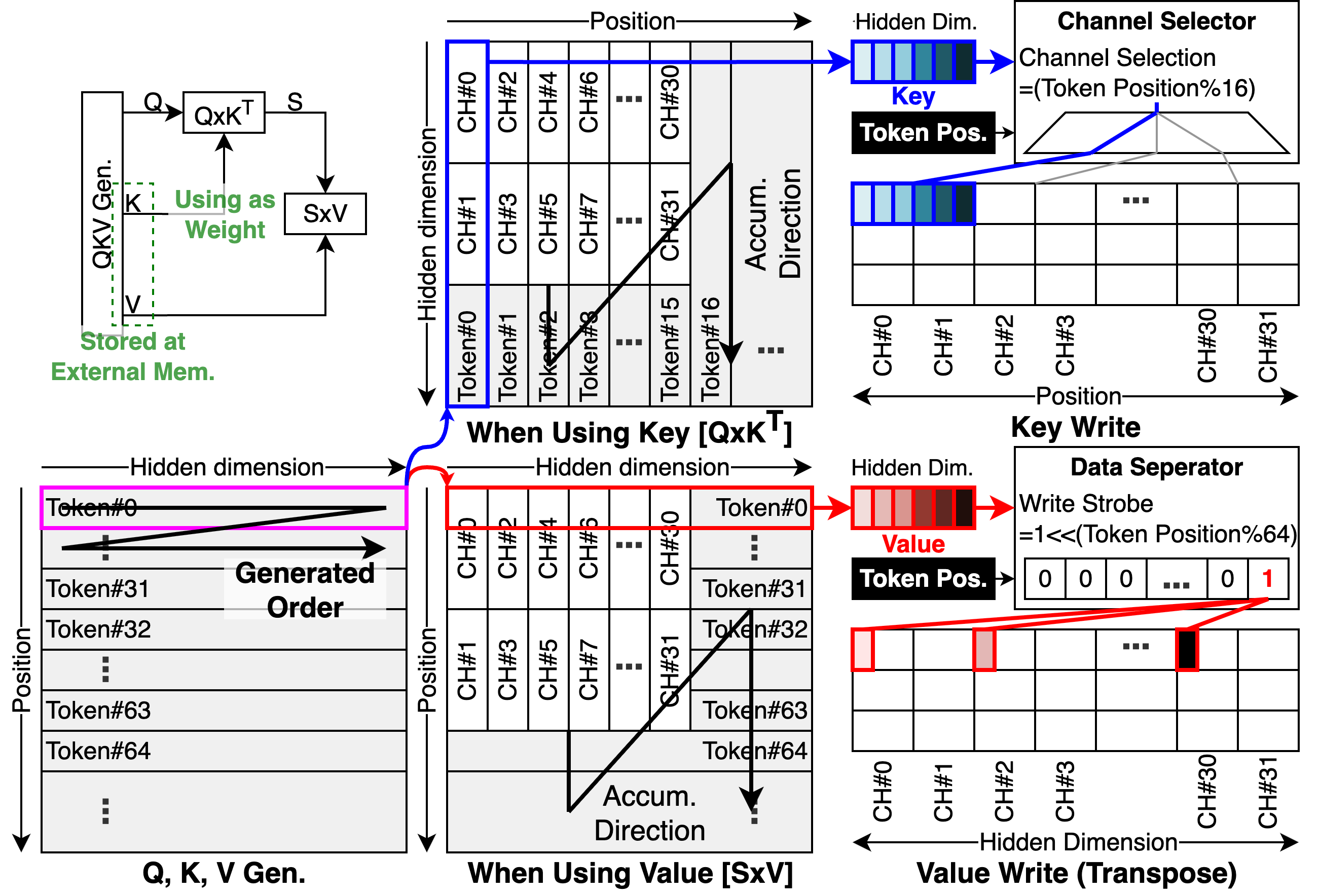}
    \caption{Key-Value write scheme that enables efficient retrieval of key-value pairs without data rearrangement.}
    \label{fig_kv_write}
\end{figure}

The efficient, streamlined dataflow in Adelia is enabled through a hardware-aware memory mapping system, as shown in Fig.\ref{fig_mem_mapping}. The software responsible for memory mapping aligns model parameters and activations with Adelia's dataflow requirements, allowing the DMA to directly transfer weights to the MXEs. This direct transfer eliminates the need for intermediate data reshaping or buffering, resulting in significantly reduced overhead.

The memory mapper software is central to maximizing Adelia’s efficiency by analyzing model architectures and parameters to create optimal memory allocation strategies. To accommodate the distinct characteristics of model data, the mapper employs a hybrid approach comprising both offline and online components. For static parameters such as weights, the mapping is computed offline at compile time. It accounts for hardware constraints such as memory channels, burst size, and the number of compute units, and accordingly determines tiling and padding schemes. In particular, it partitions multi-head attention weights into head-wise tiles and feed-forward network weights into column-wise tiles, aligning them with hardware specifications to maximize bandwidth utilization. In contrast, dynamic data, specifically the KV caches, requires run-time mapping as it grows with context length. This is handled online by the RCP, which computes addresses on-the-fly to manage the dynamic allocation of KV caches states during inference. This fine-tuned mapping enables efficient burst transfers, minimizes memory bottlenecks, and sustains high-throughput processing for large-scale models.

Additionally, Fig.~\ref{fig_kv_write} demonstrates the unique key-value write scheme employed by Adelia. It is explicitly designed to pre-arrange KV caches in memory to align with the specific access patterns of subsequent attention operations, specifically the query-key (QK) and score-value (SV) multiplication. As shown in the figure, the key of a single token is mapped to adjacent memory channels, which alignment allows the MXE to retrieve key vectors for the QK multiplication using simple, contiguous reads. Conversely, the value of a single token is distributed across alternating channels using a strided write pattern. This effectively performs an implicit transpose during the write phase. The primary impact of this dual-scheme approach is the maximization of effective memory bandwidth during the attention block. Without this hardware-aware write scheme, the read operation would be required to perform costly on-the-fly transpose or inefficient gather operations to align key-value vectors. By handling data arrangement during the write phase, which occurs only once per generated token, we ensure that the more frequent read operations, which access the entire K/V caches at each auto-regressive step, are performed in contention-free burst transfers. This optimization contributes directly to the high memory bandwidth efficiency.

\subsection{Systolic Parameter Path}

\begin{figure}[t]
    \centering
    \includegraphics[width=3.4in]{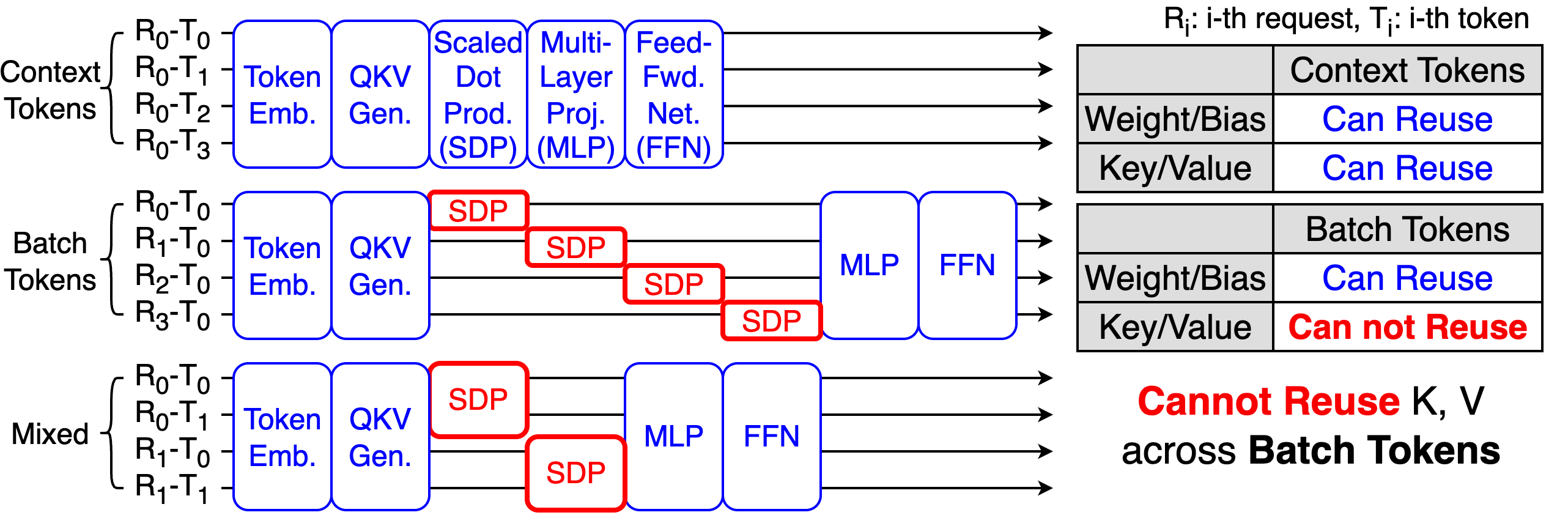}
    \caption{Reusability of weight and key-value in LLM inference across different types of tokens.}
    \label{fig_reuse}
\end{figure}

\begin{figure}[t]
    \centering
    \includegraphics[width=3.4in]{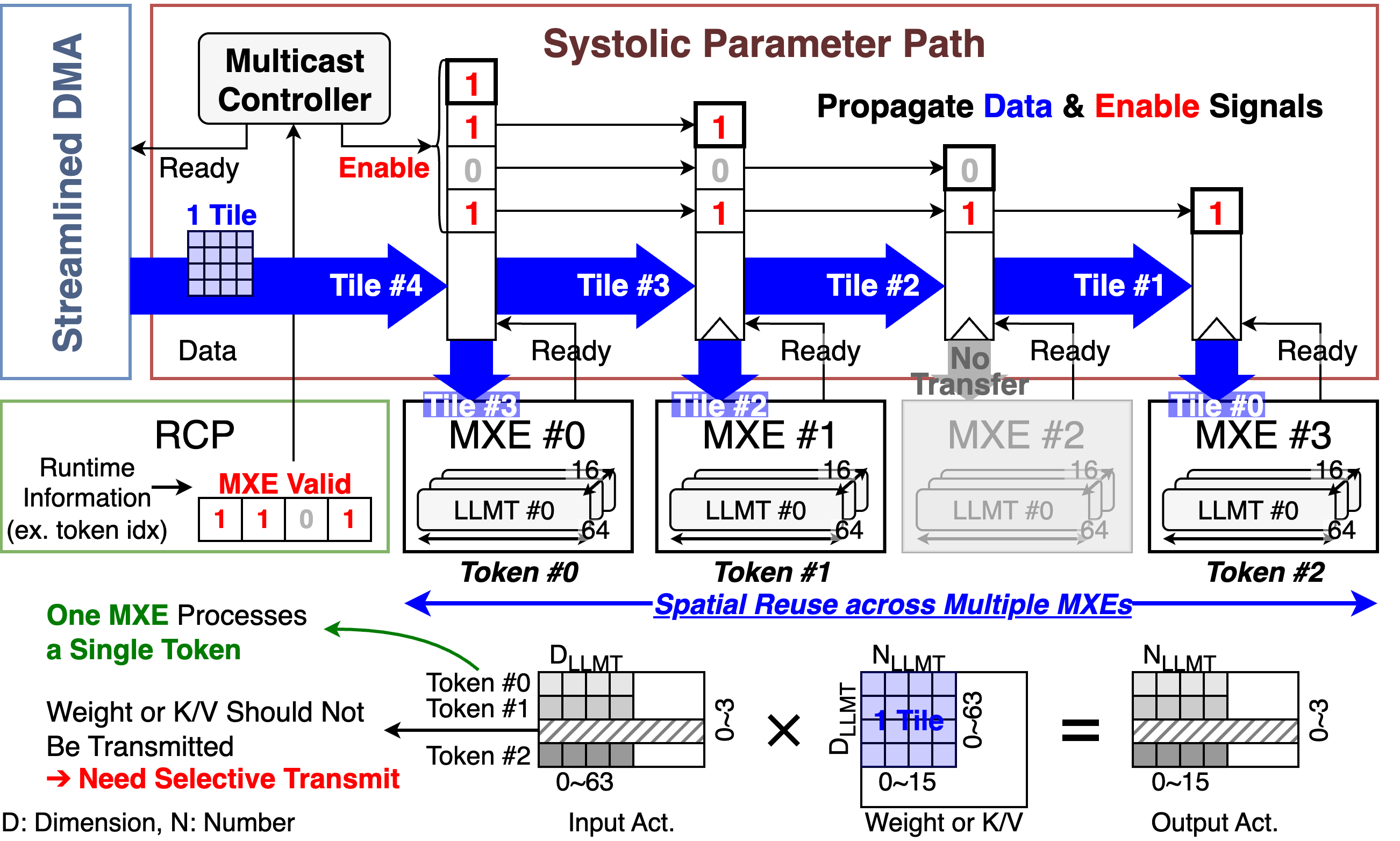}
    \caption{Systolic parameter path for spatial data reuse during LLM inference.}
    \label{fig_spp}
\end{figure}

Fig.~\ref{fig_reuse} summarizes reuse opportunities for weights and K/V caches under two modes. The first mode is single-request, multi-token processing, termed context mode. The second mode is multi-request, batch processing, termed batch mode. In both modes, model parameters (i.e., weights and biases) can be reused across all tokens and requests being processed. In contrast, the K/V cache is maintained per-request and is reusable only within the given request for attention computations in prefill and decode, with no reuse across requests. Consequently, reuse opportunity is large in context mode that further increases with longer prompt length, whereas in batch mode, only weights are reused across requests while K/V caches remain private to each request.

The reusable data must be fetched once from external memory and be distributed appropriately depending on the mode. Therefore, the SPP in Adelia exploits the reuse opportunities spatially by propagating weights and K/V caches from external memory to MXEs. As shown in Fig.~\ref{fig_spp}, the SPP forms a systolic interconnect that propagates data with a minimal delay while reducing redundant memory access. A selective multicast scheme delivers each transfer only to MXEs that need it. The SPP respects the reuse patterns of LLM inference. The weights are fetched once and multicast to MXEs for concurrent use, while K/V caches remain request-specific and are forwarded only to the MXEs assigned to that request. This organization is especially beneficial for long contexts and large batches, where spatial reuse on-chip replaces duplicate accesses to external memory. By reducing unnecessary fetches and keeping data in flight to the MXEs, the SPP increases utilization of the compute fabric and avoids memory-side bottlenecks that commonly arise in LLM inference.

\section{Compute Engines}
\label{05}

\subsection{Matrix Execution Engine}

\begin{figure}[t]
    \centering
    \includegraphics[width=3.4in]{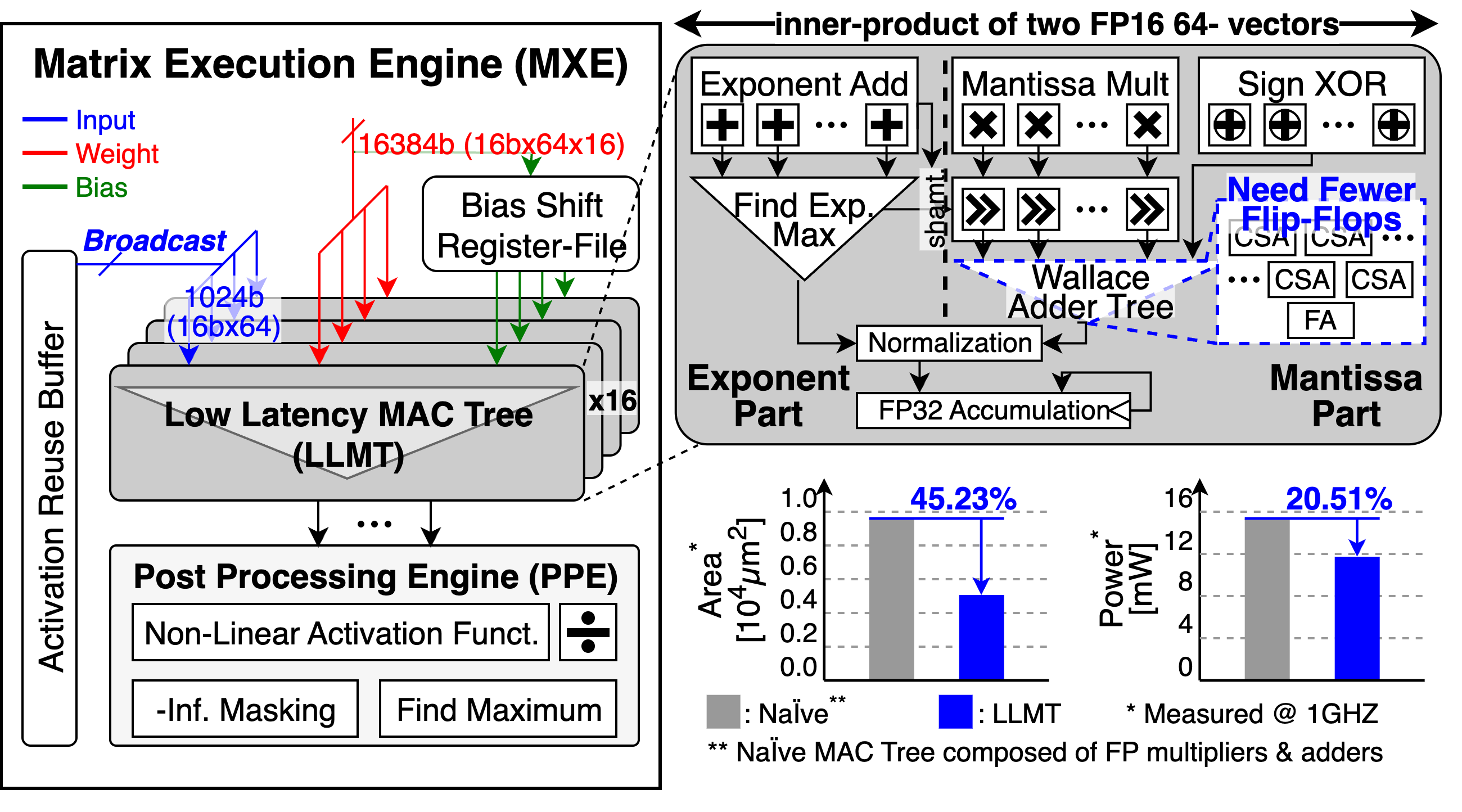}
    \caption{Microarchitecture of matrix execution engine and its low latency MAC tree design with optimal area and power.}
    \label{fig_mxe}
\end{figure}

As shown in Fig.~\ref{fig_mxe}, the MXE is Adelia’s primary compute engine for high-throughput GEMM, which dominates LLM inference. Each MXE integrates 16 low-latency MAC trees (LLMTs) that execute FP16 dot products in parallel. Each dot product operates on two 64-element vectors. Operands arrive from two sources. Activations are broadcast from the on-chip scratchpad to all LLMTs, and weights and K/V caches are delivered to the LLMTs by the SPP with deterministic latency. Since external memory bandwidth is provisioned to match aggregate LLMT throughput, the MXE sustains continuous operation without memory-induced stalls and maintains high utilization for large GEMM workloads.

Moreover, the LLMT adopts a custom-designed floating-point MAC architecture that separates the exponent and mantissa computation paths. In this decomposed MAC tree architecture, exponents are first reduced to a global maximum, and mantissas are accumulated in a shared exponent domain with deferred normalization realized by a Wallace adder tree. This eliminates per-stage normalization and shortens the summation critical path, reducing the pipeline depth between vector inputs and the final dot-product result. Compared to a naive floating-point MAC tree, in which the reduction is implemented as a cascade of floating-point adders, the LLMT occupies 45.23\% less area and consumes 20.51\% less power.

The post-processing engine (PPE) within the MXE executes model-specific non-GEMM operations, including non-linear activation functions such as GELU, positional encodings such as rotary positional embedding and masking. In addition, because softmax incurs long latency, the PPE first computes the maximum value per-row to enable an efficient evaluation of softmax. With the per-row maximum available, the VXE performs the remaining steps, so the two paths overlap and stalls are reduced. The detailed pipelining scheme of this MXE-VXE cooperation is further elaborated in Section.\ref{SectionVXE}. All PPE functions run inline on the MXE datapath, and LLMT outputs are consumed immediately without extra buffering. Depending on the functions, the PPE operates alone or together with the VXE. This cooperation hides the softmax latency, prevents pipeline bubbles, and allows Adelia to support the full range of LLM inference operations without unnecessary delay.

By aligning the architecture of the LLMTs with the memory bandwidth, the MXE is able to handle a full range of LLM operations efficiently. This makes it ideal for high-throughput environments where LLM inference is required.

\subsection{Vector Execution Engine} \label{SectionVXE}

\begin{figure}[t]
    \centering
    \includegraphics[width=3.4in]{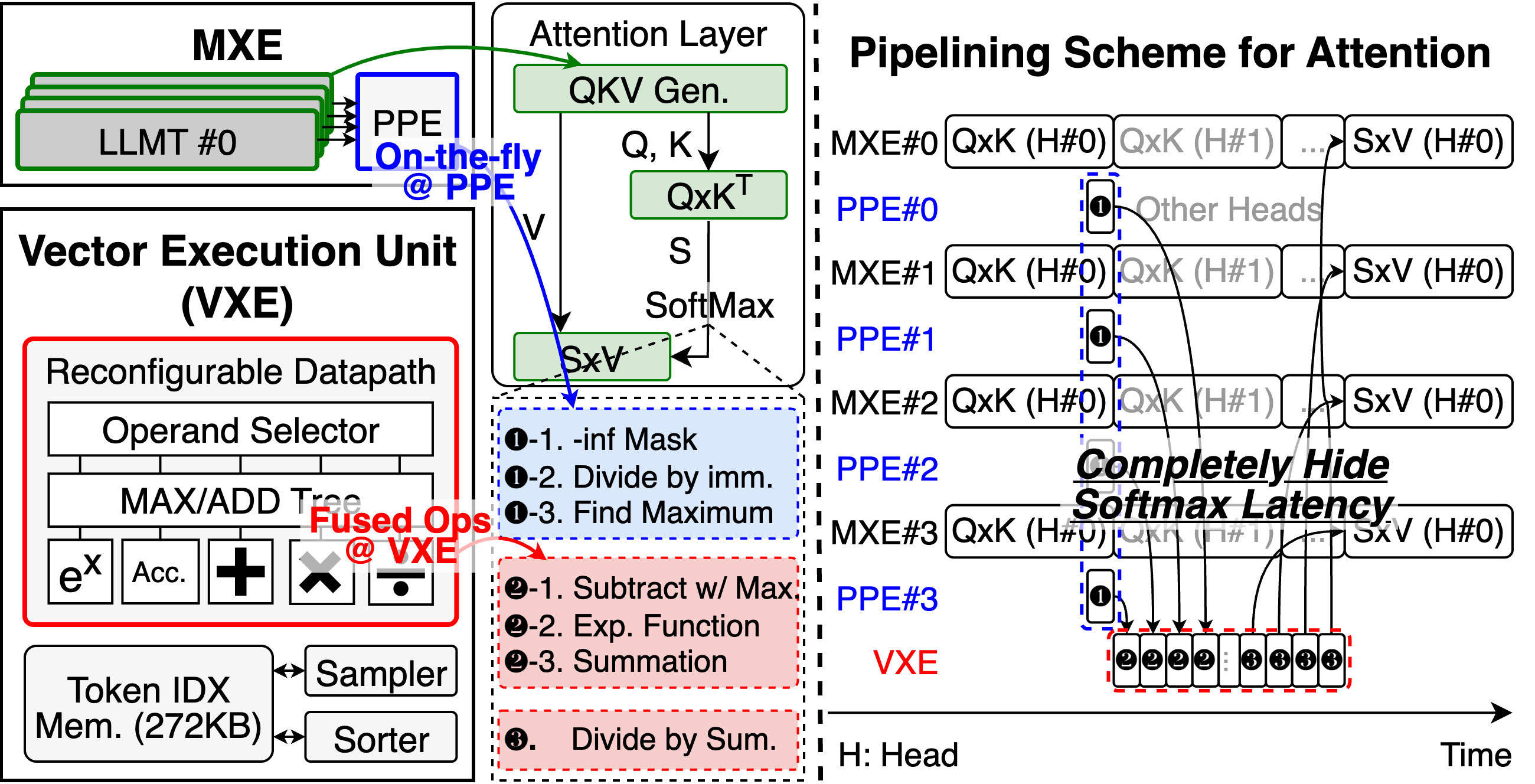}
    \caption{Microarchitecture of vector execution engine and Adelia's pipelining scheme.}
    \label{fig_vxe}
\end{figure}

The VXE implements a reconfigurable datapath with 64-lane ALUs, a sorter, and a sampler. It efficiently supports non-GEMM operations such as token embedding, normalization, softmax, and sampling. As shown in Fig.~\ref{fig_vxe}, the reconfigurable datapath enables fused operations by selectively activating specific functional units within a pre-defined sequence based on the instruction. By dynamically enabling only the necessary units, multiple vector and element-wise operations can be executed in a single execution call rather than as separate invocations. The control overhead and pipeline gaps are reduced, shortening the latency of vector processing. Although these vector operations account for a small fraction of the total arithmetic in LLMs, they often occupy a disproportionate share of runtime without fusion of operations, so accelerating them is essential to keep MXE throughput and external memory utilization high. Softmax operations often account for a significant fraction of the total runtime, primarily due to their reliance on global row statistics, such as finding the maximum for numerical stability and the sum for normalization. This dependency creates a synchronization barrier that forces the compute pipeline to stall until the entire row is processed. Adelia employs a cooperative pipelining strategy between the MXEs and VXE, as illustrated in Fig.~\ref{fig_vxe}. The MXEs perform the matrix products for QK and SV multiplication that surround the softmax operation. The PPE on the MXE pre-computes the per-row maximum on-the-fly to set up an efficient softmax evaluation. The VXE then completes softmax with a fused sequence that subtracts the per-row maximum computed by the PPE, applies exponentiation, accumulates the row sum, and finally normalizes by that sum. Fusing subtraction, exponentiation, and summation into one invocation reduces latency substantially and allows softmax to overlap with concurrent GEMMs on other heads or timesteps. This pipelined cooperation hides the long latency of softmax and maintains high utilization across the attention block.

The VXE handles the final token selection on-chip by processing the logit vector from the LM head. The sorter first identifies top-k candidates, and the sampler subsequently generates the next token using decoding strategies such as nucleus sampling. Integrating these functions into a dedicated hardware pipeline provides end-to-end on-chip LLM inference. This is critical for avoiding software intervention and costly off-chip access latency during the most sensitive part of the decode phase.

\section{LLM Inference Control Flow}
\label{06}

\subsection{RISC Control Processor}

\begin{figure}[t]
    \centering
    \includegraphics[width=3.4in]{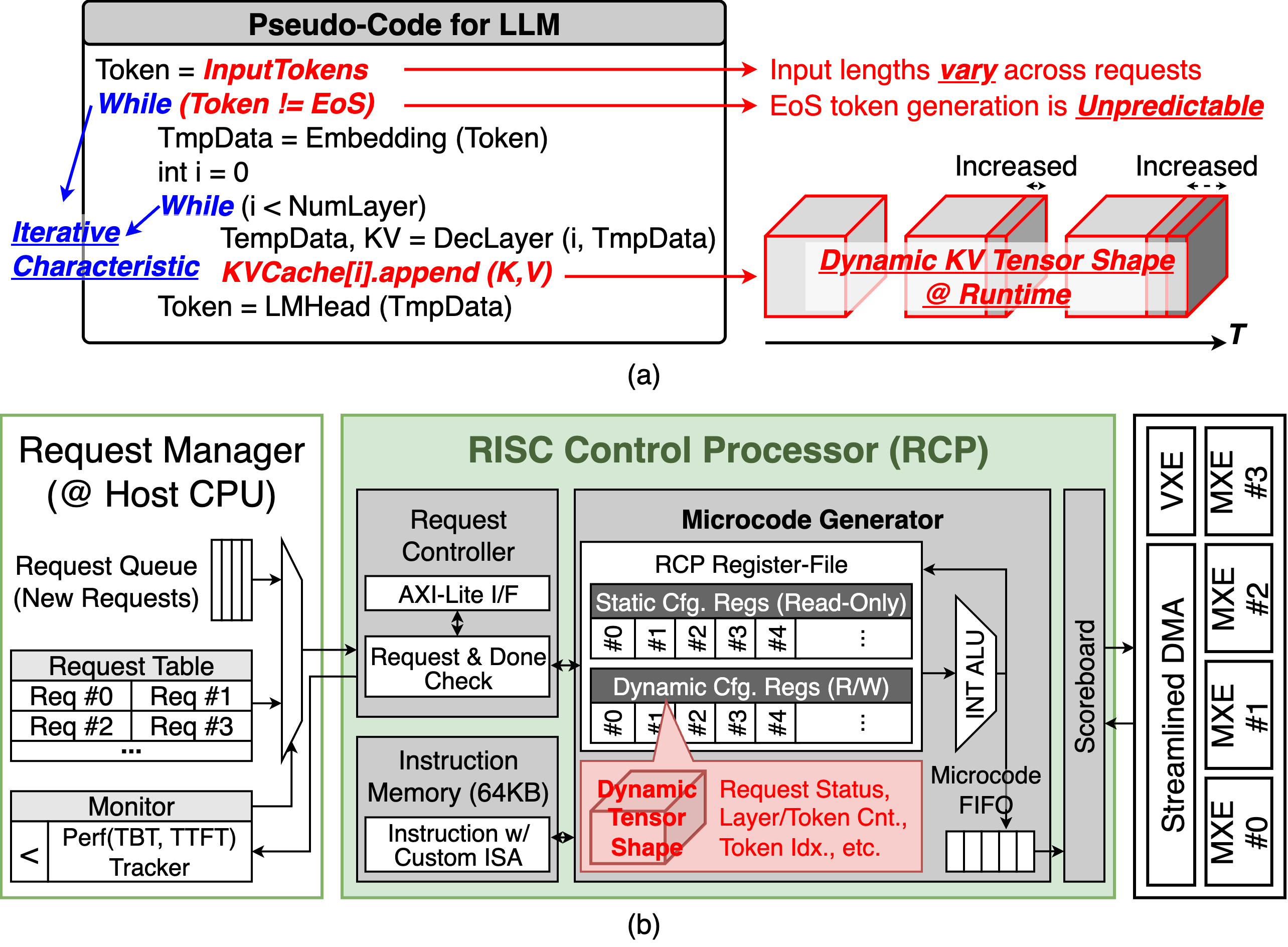}
    \caption{(a) Dynamic characteristics of LLM inference workloads. (b) Microarchitecture of RISC control processor managing request status for runtime orchestration}
    \label{fig_rcp}
\end{figure}

LLM inference with multiple concurrent requests exhibits a regular iteration across layers but highly variable behavior across tokens, as shown in Fig.~\ref{fig_rcp}(a). Layer-level work repeats deterministically, whereas token-level execution depends on each request’s input prompt length and on a generation length that is unpredictable because the decode phase stops when an EoS token appears. In addition, K/V caches are maintained per-request and expand during prefill and decode phases, so their footprint is not statically fixed during execution. These characteristics make it difficult to utilize the accelerator efficiently with a single program code.

To address this variability, the RCP orchestrates execution at runtime as shown in Fig.~\ref{fig_rcp}(b). The RCP integrates a 64 KB instruction memory (IMEM), a UINT64 ALU with register file, and a scoreboard. It fetches instructions from IMEM and, using dynamic configuration values in the register file, derives engine-specific microcode for the MXEs, the VXE, and the streamlined DMA subsystem. The generated microcode carries the current tensor shapes and other runtime parameters. The scoreboard tracks per-engine status and data readiness and issues microcode to each engine once its data dependencies are met, ensuring that sequencing is preserved and resources remain busy. In summary, by dynamically generating engine-specific microcode from a single high-level program, the RCP circumvents the limitations of static compilation and efficiently manages the inherent variability of LLM workloads at runtime.

\subsection{Dual-Mode Parallelism}

\begin{figure}[t]
    \centering
    \includegraphics[width=3.4in]{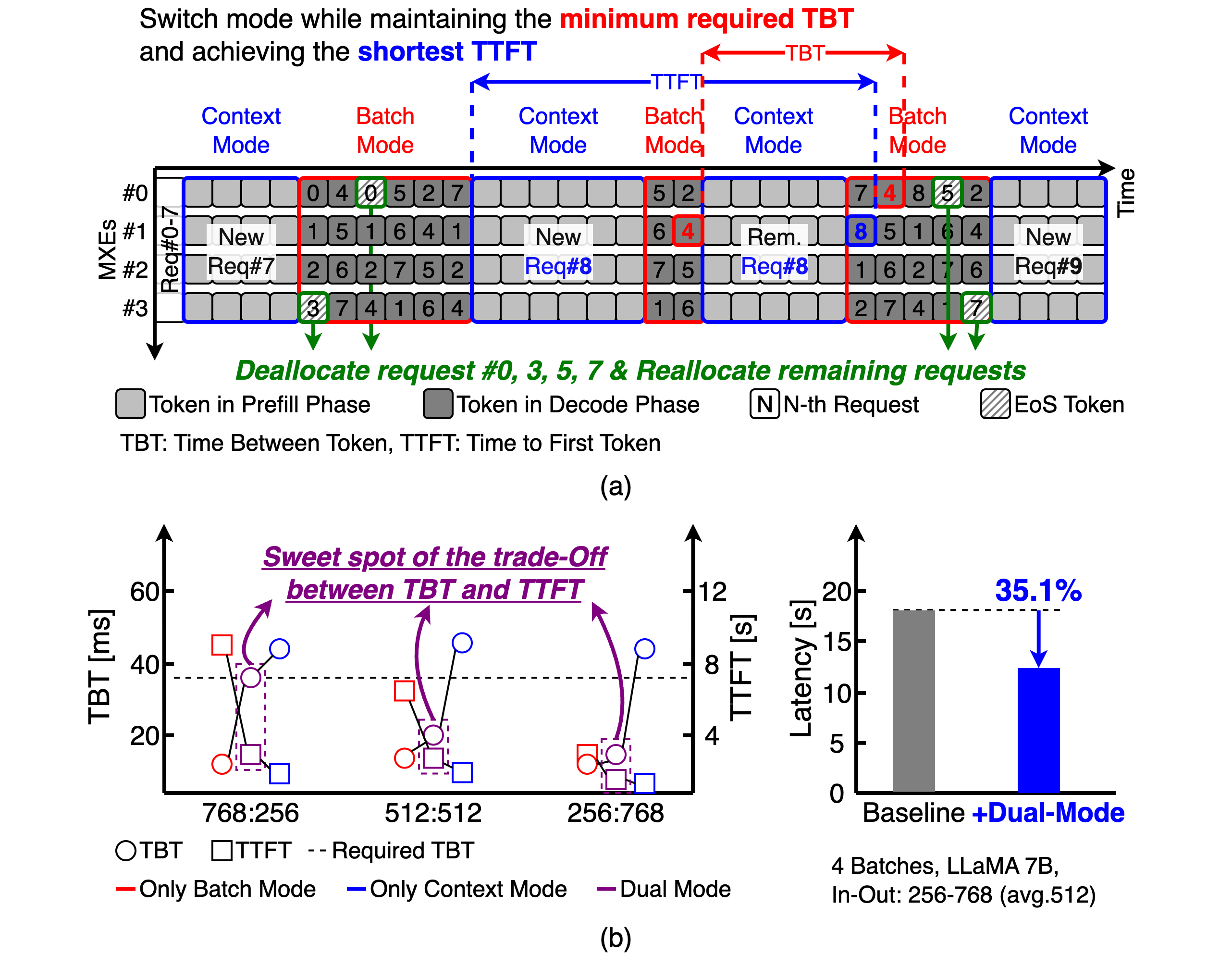}
    \caption{(a) Continuous batching with dual-mode parallelism and (b) its effect on TBT-TTFT and end-to-end latency.}
    \label{fig_scheduling}
\end{figure}

Conventional request scheduling often yields low performance because input prompts and generation outputs are padded to the longest sequence in a batch, which reduces hardware utilization. To sustain high utilization and minimize idle time, Adelia employs dual-mode parallelism under RCP control, as shown in Fig.~\ref{fig_scheduling}(a). This strategy is built on two distinct operational modes. Context mode processes multiple tokens from a single new request in parallel, which is ideal for the compute-intensive prefill phase. This mode allows Adelia to minimize TTFT, benefiting interactive applications that prioritize fast first responses. Meanwhile, batch mode processes a single token from multiple concurrent requests simultaneously. This approach is tailored for the memory-bound decode phase and is specialized for minimizing TBT, which ensures high system throughput in multi-user scenarios. By enabling the RCP to switch between these modes, continuous batching is supported natively in hardware, where slots freed by requests terminating on an EoS event are immediately reassigned.

This dual-mode strategy effectively navigates the trade-off between TBT and TTFT, as illustrated in Fig.~\ref{fig_scheduling}(b). While a context-only mode would yield the shortest TTFT, it would fail to meet the required TBT for ongoing requests. Conversely, a batch-only mode would satisfy the TBT requirement but at the cost of a significantly longer TTFT. Adelia's performance-driven scheduling algorithm finds the "sweet spot" between these two extremes. It defaults to context mode to process new requests for the lowest possible TTFT, but preemptively switches to batch mode whenever the TBT of existing requests approaches a system-level threshold. This reactive switching ensures that throughput requirements are met without sacrificing responsiveness. As a result, for a workload with a batch size of 4 running on LLaMA-7B, the adaptive scheduling of dual-mode parallelism reduces end-to-end latency by 35.1\% compared to the baseline approach.

\section{Implementation Results}
\label{07}

\subsection{Chip Fabrication Results and Measurement System}

\begin{figure}[t]
    \centering
    \includegraphics[width=3.4in]{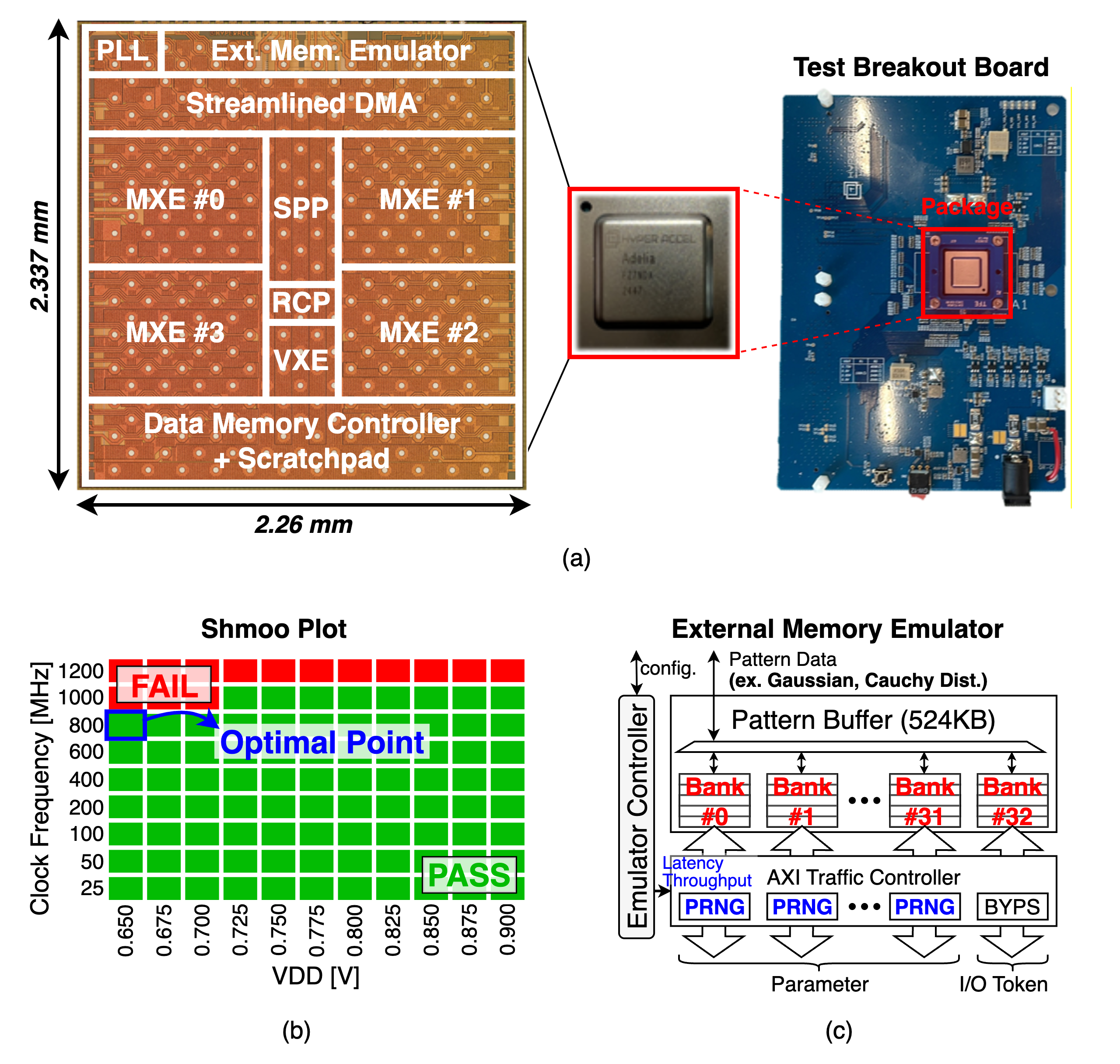}
    \caption{(a) Chip micrograph of Adelia, (b) measured Shmoo plot, and (c) block diagram of the external memory emulator used for performance evaluation.}
    \label{fig_chip}
\end{figure}

\begin{table}[t]
    \centering
    \caption{Chip specification of Adelia}
    \includegraphics[width=3.4in]{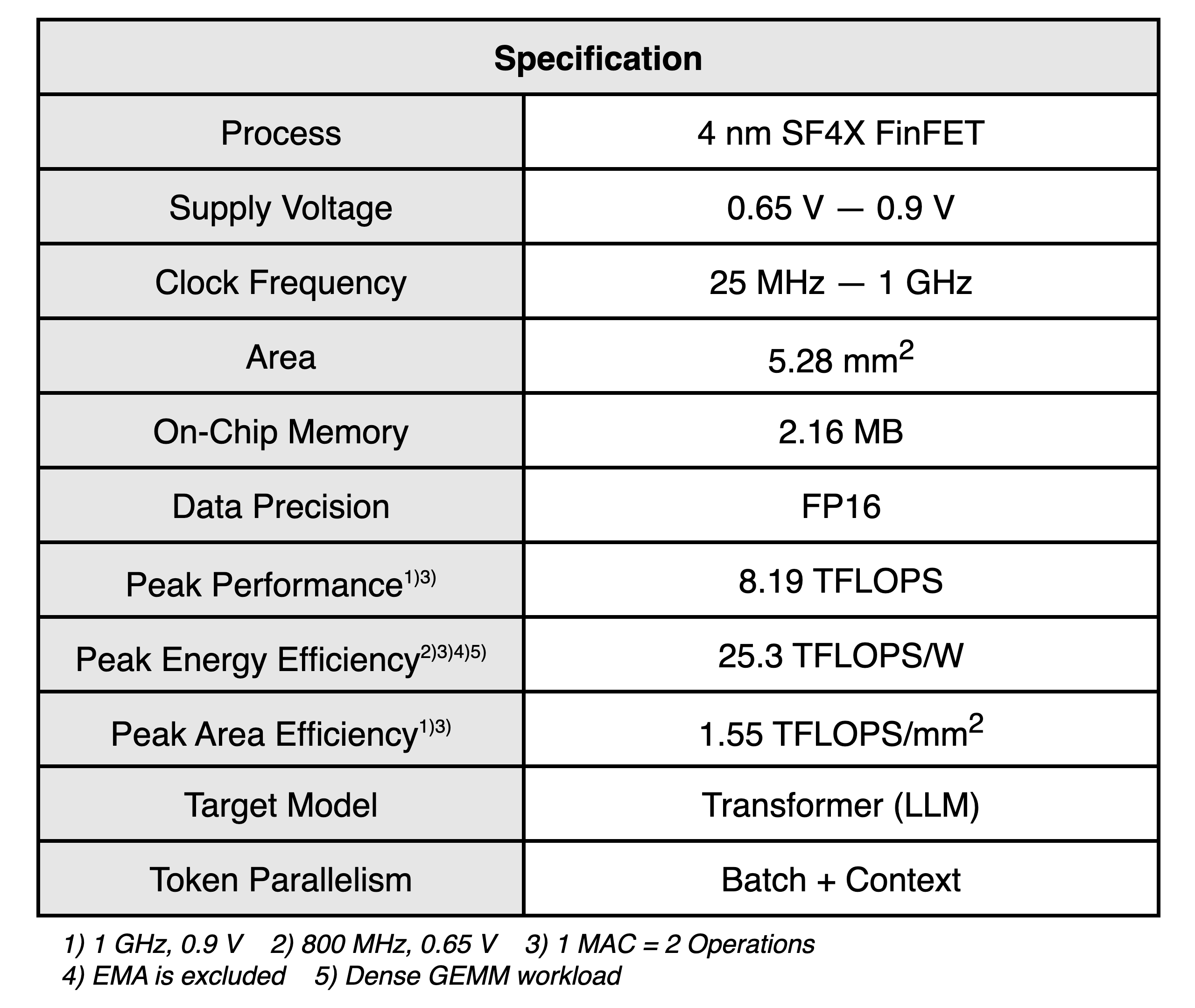}
    \label{table_spec}
\end{table}

Adelia is fabricated in a Samsung 4nm SF4X FinFET process and achieves a peak energy efficiency of 25.3 TFLOPS/W. The chip has an area of 5.28 mm², and its micrograph with its test breakout board is shown in Fig.~\ref{fig_chip}(a). In terms of area breakdown based on cell area, the four MXEs occupy the largest portion, accounting for 56.9\% of the total. The streamlined dataflow subsystem, comprising the DMA and SPP, utilizes 21.6\%, while the data memory controller, scratchpad, and on-chip data bus take up to 10.6\%. The VXE occupies 6.5\%, and the RCP along with other control logic accounts for the remaining 4.4\%. The shmoo plot shown in Fig.~\ref{fig_chip}(b) validates the chip's wide operational range, showing stable operation up to 1 GHz at 0.9 V for a peak throughput of 8.19 TFLOPS, while the peak energy efficiency is measured at 800 MHz and 0.65 V. These measurements reflect the power consumption of the core logic executing dense GEMM operations, explicitly excluding the on-chip memory emulator. The detailed block diagram of this memory emulator is shown in Fig.~\ref{fig_chip}(c). The emulator allows for independent configuration of memory throughput and latency, enabling it to mimic the effective bandwidth and timing behavior of realistic DRAM. Furthermore, it incorporates an internal pattern buffer to store test data. By utilizing configurable distribution parameters, the emulator synthesizes diverse data patterns, such as Gaussian or Cauchy distributions, to closely replicate the statistical characteristics of real-world workloads. Table~\ref{table_spec} provides a detailed summary of the chip's specifications, including its 2.16 MB of on-chip SRAM and its support for both context and batch parallelism to accelerate a broad range of transformer-based models.

Adelia is socketed on a custom test board and connected to a Xilinx VCU118 FPGA, which provides external memory access and host communication. The software stack comprises a compilation layer and a runtime layer for user applications and chip testing. To rigorously evaluate the chip despite the bandwidth and capacity limitations of the FPGA-based environment, we employ two distinct test modes. The first, performance-evaluation mode, is used to measure the intrinsic capabilities of the chip. In this mode, an on-chip memory emulator functions as an external memory, providing synthetic data streams up to 2 TB/s to isolate the chip from testbench bottlenecks. However, the actual experiments are strictly constrained to 1.64 TB/s, corresponding to the effective bandwidth of a dual-stack HBM3 configuration, to reflect realistic DRAM behavior. This mode is used to measure precise latency, throughput, and power consumption. The second, functional-test mode, validates end-to-end accuracy by running Adelia with real LLM parameters and user prompts. To overcome the VCU118’s limited DRAM capacity, an AXI address-translation block allows the FPGA DRAM to act as a cache for large LLM weights.

\subsection{Performance Analysis}

\begin{table*}[t]
    \centering
    \caption{Runtime breakdown for LLaMA-30B}
    \includegraphics[width=6.8in]{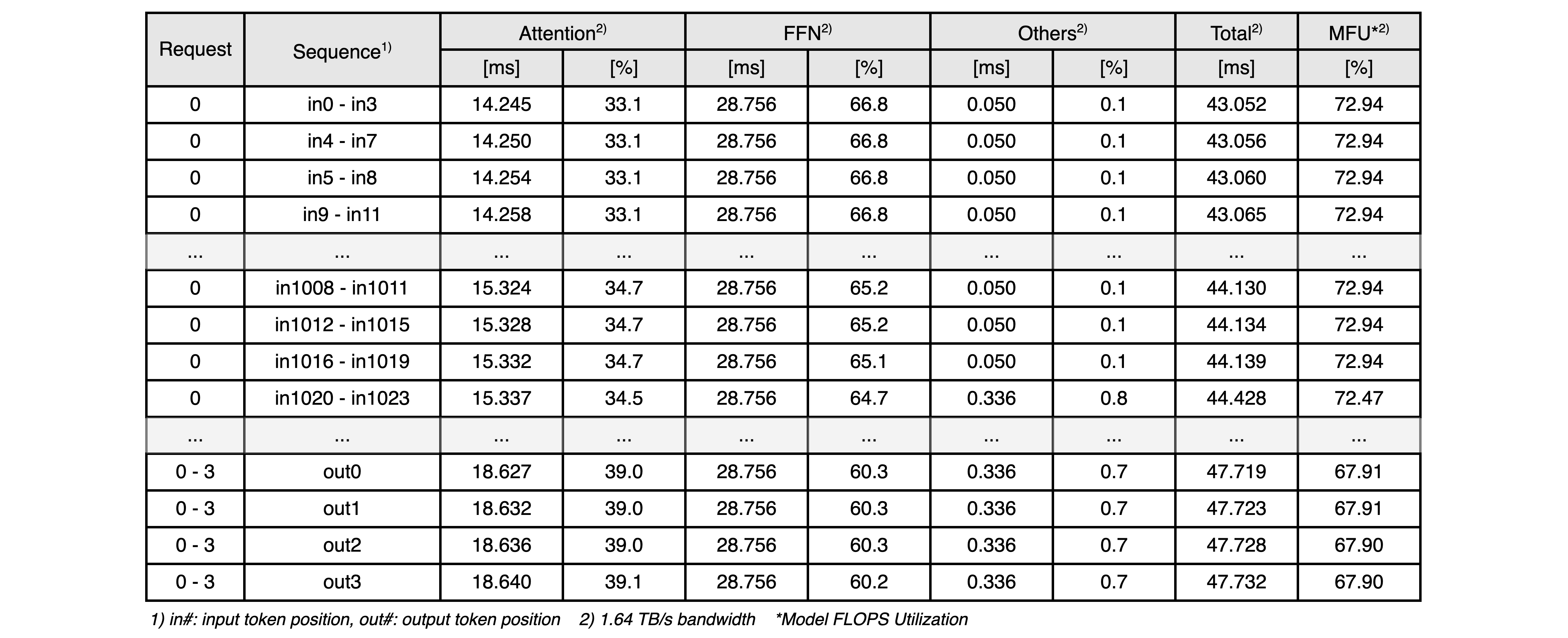}
    \label{table_runtime_breakdown}
\end{table*}

\begin{table}[t]
    \centering
    \caption{Performance across diverse models and workloads}
    \includegraphics[width=3.4in]{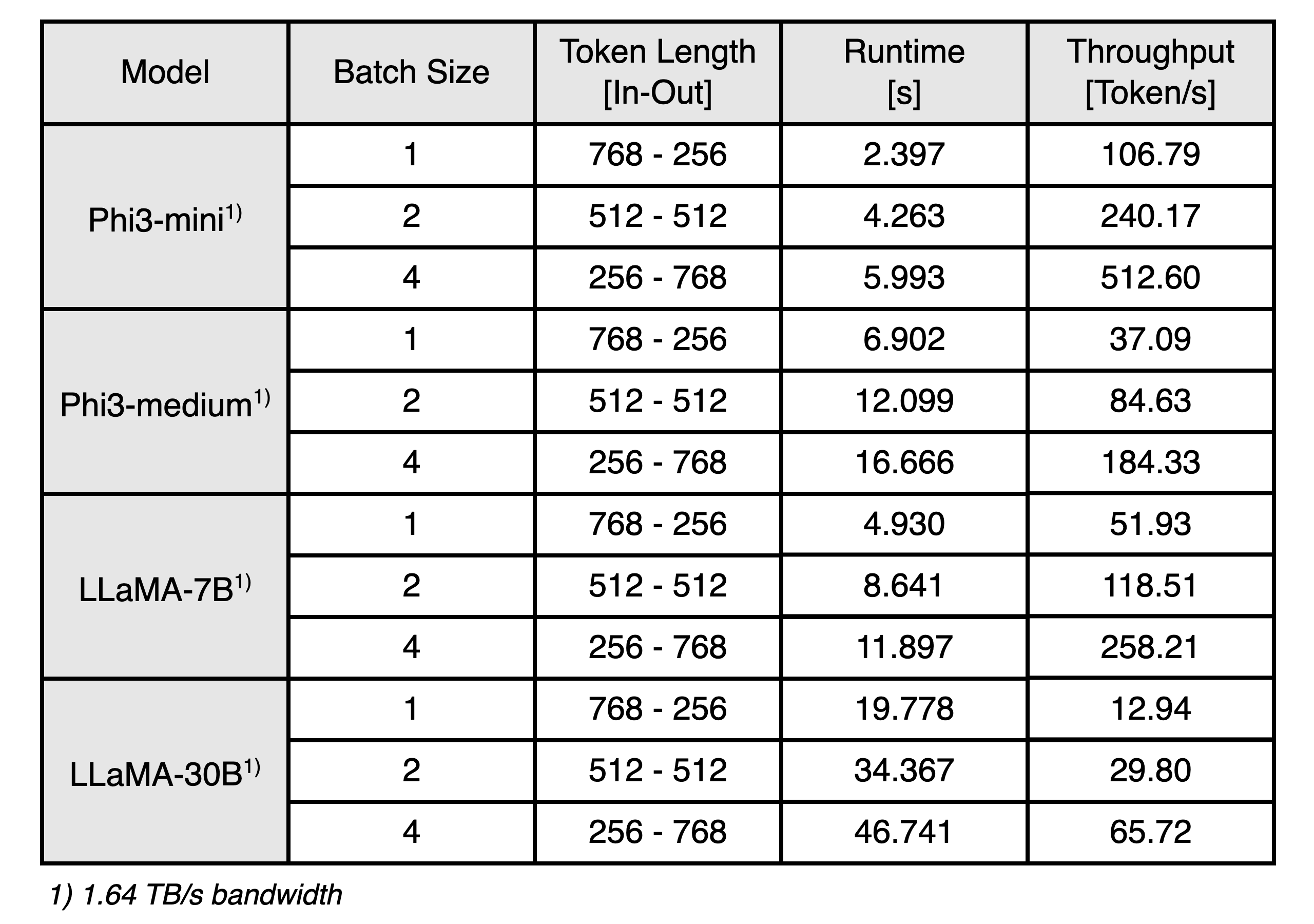}
    \label{table_performance}
\end{table}

\begin{figure}[t]
    \centering
    \includegraphics[width=3.4in]{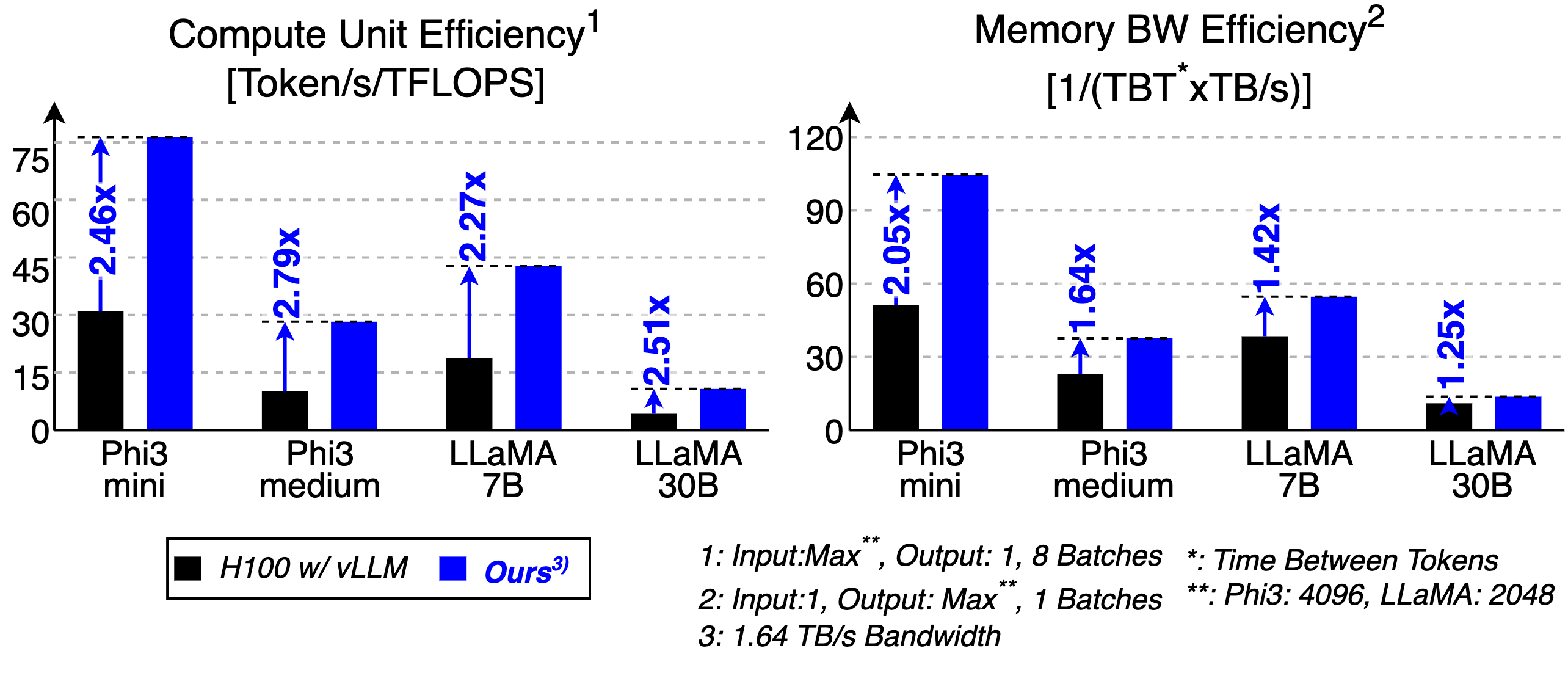}
    \caption{Compute and memory bandwidth efficiency compared to GPU system.}
    \label{fig_efficiency}
\end{figure}

\begin{table*}[t]
    \centering
    \caption{Performance comparison with previous works}
    \includegraphics[width=6.8in]{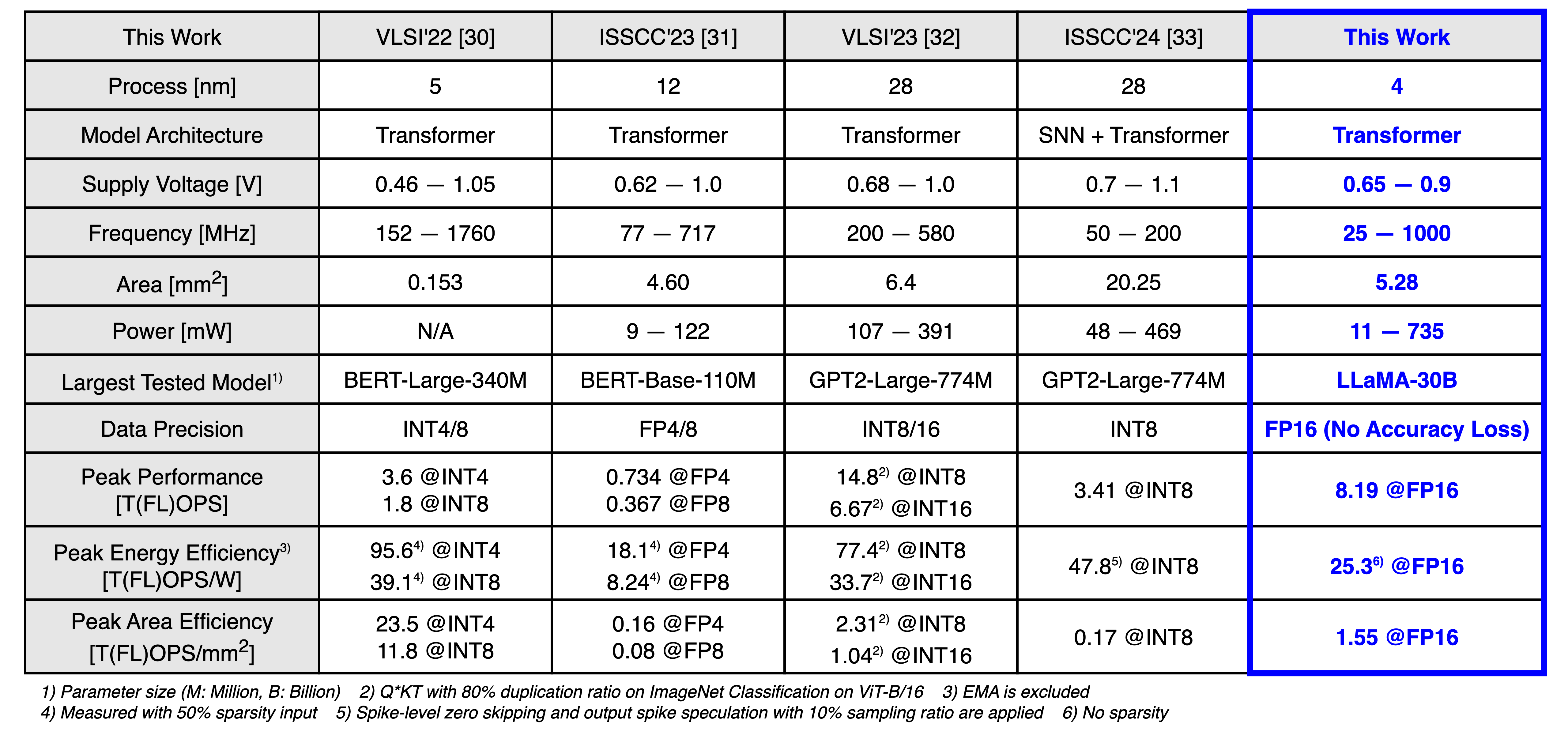}
    \label{table_comparison}
\end{table*}

Table~\ref{table_runtime_breakdown} details the iteration-level runtime breakdown at 1GHz and 1.64 TB/s external memory bandwidth for LLaMA-30B with a batch size of 4, illustrating how the computational characteristics of its core components are exhibited in the prefill and decode phases. The workload of an LLM is broadly categorized into the feed-forward network (FFN) and attention, where attention is further subdivided into projection and scaled dot product. While both FFN and attention projection have a constant O(1) computational cost per token, the cost of scaled dot product grows linearly, O(N), with sequence length N. In the prefill phase, which processes a single long-sequence request, this leads to the FFN operations with constant cost dominating the execution time at 66.8\%, allowing Adelia to achieve a high model FLOPS utilization (MFU) of 72.9\%. Meanwhile, the dynamics change in the decode phase as it processes multiple concurrent requests with each request maintaining private K/V caches. Due to the lack of dependency between these caches, the scaled dot product for each request must be processed serially, allowing only an MXE to be active for this operation. This hardware underutilization is the primary reason why the operation's runtime share increases to 39.0\% while the overall MFU drops to 67.9\%. Nevertheless, it is noteworthy that the streamlined dataflow architecture ensures high external memory bandwidth utilization across both phases. This sustained resource utilization translates directly into consistent system-level energy efficiency. Measurements show that the average power consumption remains consistent at 373 mW across both phases. Consequently, Adelia achieves 16.03 and 14.9 TFLOPS/W in the prefill and decode phases, respectively. This similarity in efficiency is attributed to Adelia's ability to maintain consistent MFU levels across both prefill and decode operations, despite the contrasting nature of the two phases.

Table~\ref{table_performance} presents a comprehensive performance summary of Adelia at 1GHz and 1.64 TB/s external memory bandwidth, highlighting its robust throughput across a wide spectrum of configurations, including various models, parameter sizes, batch sizes, and token lengths. The evaluation spans from smaller models like Phi3-mini to the significantly larger LLaMA-30B, demonstrating the capability to efficiently handle a diverse range of computational demands. Adelia remains performant and scalable across batch sizes ranging from 1 to 4 and for varied task structures. These include long-prompt summarization tasks processing an input with a length of 768 to generate an output with a length of 256, as well as more balanced conversational workloads with input and output lengths of 512.

Adelia achieves a peak throughput of 512.60 Tokens/s on Phi3-mini, while still maintaining a solid 65.72 Tokens/s on the demanding LLaMA-30B model. This effective performance scaling with increasing model size and complexity underscores the versatility and robustness of the Adelia architecture, a quality enabled by its streamlined dataflow that efficiently manages varied computational patterns.

To compare Adelia against a high-end H100 GPU system with vLLM, two figures-of-merit (FoMs) are established to evaluate its efficiency in two critical scenarios, with results shown in Fig.~\ref{fig_efficiency}. To isolate architectural efficiency from raw hardware specifications, we introduce normalized metrics that allow for a fair comparison despite vastly different peak resources. For the compute-bound prefill phase, the FoM is compute unit efficiency, measured in Tokens/s/TFLOPS. This metric normalizes throughput by the theoretical peak performance, quantifying how effectively the architecture maintains high utilization of its ALUs. For the memory-bound decode phase, the FoM is memory bandwidth efficiency, measured in 1/(TBT×TB/s). Since the inverse of TBT represents the generation throughput, this formula measures the number of tokens generated per unit of available memory bandwidth, demonstrating the effectiveness of the dataflow in maximizing effective bandwidth utilization. The compute-bound tests use a batch size of eight with maximum input length, while the memory-bound tests use a batch size of one with a single input token. The results demonstrate superior efficiency of Adelia in both cases. For the compute-bound scenario, Adelia significantly outperforms the H100 system, achieving 2.27x to 2.79x higher compute unit efficiency. In the memory-bound scenario, Adelia also maintains a consistent advantage, delivering 1.25x to 2.05x higher efficiency across all tested models. These advantages confirm that the specialized dataflow architecture of Adelia is more efficient than the leading GPU solution for both compute- and memory-intensive phases of LLM inference. Crucially, these efficiency gains are achieved without compromising model fidelity. To validate this, we conducted an end-to-end evaluation using the LAMBADA~\cite{paperno2016lambada} benchmark on the LLaMA-30B model. Adelia achieved an accuracy of 77.14\%, exactly matching the baseline performance measured on the H100 system using the same FP16 precision.

\subsection{Comparison with Previous Works}

Table~\ref{table_comparison} provides a detailed comparison of Adelia with several recent state-of-the-art accelerators. The comparison includes various transformer-oriented accelerators from VLSI’22~\cite{keller202217}, ISSCC’23~\cite{tambe202322}, and VLSI’23~\cite{wang202328nm}, as well as a hybrid spiking-neural-network (SNN) and transformer design from ISSCC’24~\cite{kim202420}. These prior works represent significant advancements in their respective process nodes, ranging from 28nm to 5nm. A fundamental architectural choice that differentiates Adelia is its native support for the FP16 data type. This decision is driven by the auto-regressive nature of LLM inference, where models generate tokens sequentially. This process is highly sensitive to precision, as minor quantization errors from low-precision formats like INT4/8 or FP8 can accumulate, leading to significant accuracy degradation over long sequences. Prioritizing this high-precision arithmetic is a deliberate trade-off.

For instance, Adelia’s peak energy efficiency of 25.3 TFLOPS/W and area efficiency of 1.55 TFLOPS/mm$^2$ are concessions made for accuracy, compared to low-precision designs. Despite this focus on accuracy and the use of more complex FP16 arithmetic, the peak performance of Adelia remains superior due to the efficiencies in its architecture. Specifically, the significant performance advantage is a direct result of the specialized MAC-tree compute units and the complementary streamlined dataflow. Furthermore, this performance is validated on the large-scale LLaMA-30B model, which is the differentiating factor with previous works that only evaluate on significantly smaller models such as GPT2-Large-774M and BERT-Large-340M, highlighting Adelia's proven capability for modern, demanding LLM workloads.

\subsection{Exploration of Scalability with Simulator}

\begin{figure}[t]
    \centering
    \includegraphics[width=3.4in]{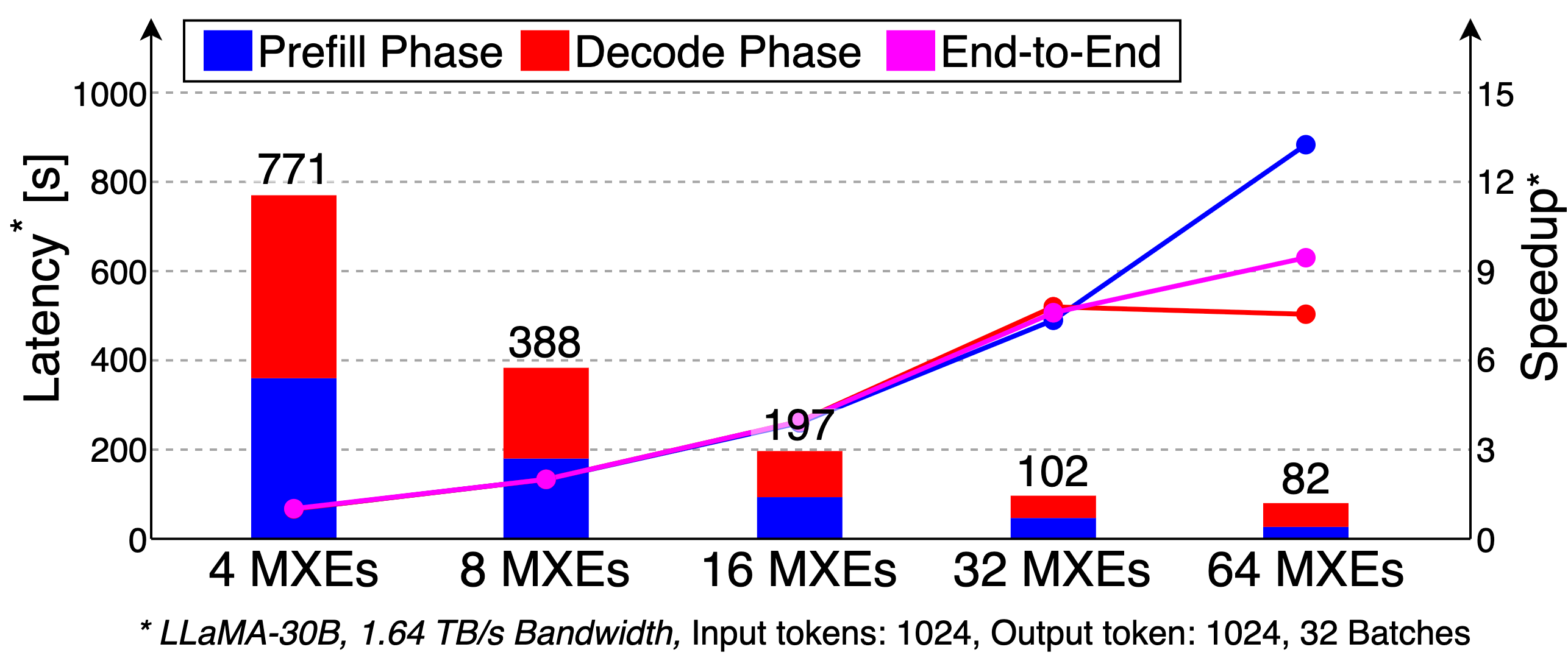}
    \caption{The intra-chip scalability of Adelia.}
    \label{fig_scalability}
\end{figure}

The scalability of Adelia is evaluated by measuring its runtime using an in-house simulator. To ensure rigorous performance analysis, the simulator is designed to capture realistic memory behaviors by incorporating effective DRAM throughput and latency constraints. We vary the number of MXEs from 4 up to 64 in powers of two, while maintaining a constant external memory bandwidth fixed at the baseline 1.64 TB/s. The results, detailed in Fig.~\ref{fig_scalability}, are for a LLaMA-30B workload with 32 batches, an input length of 1024, and an output length of 1024. Adelia demonstrates high scalability when the number of MXEs is at or below the batch size. Increasing the MXE count from 4 to 32 results in near-linear speedups of 7.31x, 7.78x, and 7.55x for the prefill, decode, and E2E phases, respectively. However, when the MXE count is increased to 64, exceeding the batch size, their performance characteristics diverge. While the prefill phase continues to scale well to a 13.22x speedup, the decode phase performance saturates. This is a direct consequence of the auto-regressive nature of decoding, where the computation is fundamentally limited by the 32 independent requests in the batch.

This performance divergence is rooted in the overhead of vector operations presented throughout the model. This effect is particularly pronounced within the attention, which behaves differently in the prefill and decode phases. In the prefill phase, an increasing number of MXEs allows a larger number of tokens to be processed in parallel, which makes the overhead from non-parallelized vector operations more prominent as the matrix computations accelerate. Conversely, during the decode phase, only a single new token is processed per request in the attention step, regardless of the number of available MXEs. Therefore, the vector operation workload does not scale with additional engines, and its relative overhead is not significant, making the per-request latency the primary bottleneck.

\section{Conclusion}
\label{08}

This paper presents Adelia, a 4nm LLM inference accelerator designed to resolve the fundamental bimodal bottleneck between the compute-bound prefill and memory-bound decode phases. Its streamlined dataflow in the core, enabled by a streamlined DMA and an SPP, aligns memory bandwidth with high-throughput MXEs to maximize resource utilization. A key feature of Adelia is its dual-mode parallelization, arranged by an RCP that dynamically switches between context and batch modes for adaptive scheduling like continuous batching. Fabricated in a 4nm process, Adelia   demonstrates robust performance across a spectrum of models and workload configurations, while showing significantly higher memory and compute efficiency than the leading H100 GPU system. By successfully demonstrating this performance, the Adelia chip validates its architecture as a powerful and scalable hardware solution capable of handling the demanding workloads of modern LLMs. Building on this foundation, our next-generation accelerator is under development, featuring an evolved streamlined dataflow and support for advanced quantization techniques. This future iteration aims to deliver a fully deployment-ready chip integrated with physical DRAM to further validate system-level performance in real-world environments.

\bibliographystyle{IEEEtran}
\bibliography{IEEEabrv, 98_references}

\end{document}